\documentclass[11pt,reqno]{amsart}
\usepackage[T1]{fontenc}
\usepackage{lmodern}
\usepackage{amsmath,amssymb,mathtools}
\usepackage{microtype}
\usepackage{tikz}
\usepackage[hidelinks,hypertexnames=false]{hyperref}
\numberwithin{equation}{section}
\newtheorem{theorem}{Theorem}[section]
\newtheorem{lemma}[theorem]{Lemma}
\newtheorem{proposition}[theorem]{Proposition}
\newtheorem{corollary}[theorem]{Corollary}

\newtheorem{maintheorem}{Theorem}

\theoremstyle{definition}
\newtheorem{definition}[theorem]{Definition}
\newtheorem{construction}[theorem]{Construction}
\newtheorem{example}[theorem]{Example}
\theoremstyle{remark}
\newtheorem{remark}[theorem]{Remark}
\newtheorem*{remark*}{Remark}

\hypersetup{
  pdftitle={Quantum Tanner Codes from Cube Complexes and Quaternionic Lattices},
  pdfauthor={Nadia S. Larsen and Alina Vdovina}
}

\title[Quantum codes from cube complexes and lattices]{Quantum Tanner codes from cube complexes and quaternionic lattices}
\author[Larsen]{Nadia S. Larsen}
\address{Department of Mathematics, University of Oslo, Norway}
\email{nadiasl@math.uio.no}
\author[Vdovina]{Alina Vdovina}
\address{CUNY Graduate Centre and City College, USA}
\email{avdovina@ccny.cuny.edu}
\date{December 6, 2026}

\begin{document}

\begin{abstract}
We construct binary quantum Tanner codes from quaternionic congruence
quotients and directional cube complexes. Left and right multiplication
by arithmetic generating sets defines four-type square complexes with
strict Cartesian framings and directional Ramanujan bounds. For every
positive arithmetic characteristic and every prescribed rate
$R\in(0,1)$, suitable fixed component codes give unconditional qLDPC
families of rate at least $R$ and positive relative distance, with a
linear-time decoder from exact syndromes.

We prove a spectral distance and decoding theorem for compatible
square data with changing local coordinates, following the
minimum-line-norm and mismatch arguments of Leverrier and Z\'emor.
Strict Cartesian framings make the arithmetic construction compatible
with any fixed pair of component codes. Two-sided product expansion
then supplies the required robust pairs through a terminating finite
selection procedure. With the local data fixed, the sparse check
matrices are constructible in $O(n\operatorname{polylog}n)$ bit
operations from the congruence data.

For top-dimensional tensor checks, non-antipodal corner selectors
ensure commutation in every dimension. We establish dimension and
sparsity bounds, a fiber decomposition giving sharper dimension
estimates, and explicit three-dimensional quaternionic families.
\end{abstract}

\maketitle

\section{Introduction}

Error-correcting codes provide a mathematical framework for recovering
information after some of its coordinates have been altered. A binary
linear code is a subspace of $\mathbb F_2^n$, and its minimum distance is
the smallest number of nonzero coordinates of a nonzero codeword. Its
rate is its dimension divided by $n$. Gallager introduced low-density
parity-check (LDPC) codes, in which the defining parity checks involve
few coordinates and each coordinate participates in few checks
\cite{Gal}. For a family of codes, these bounds are independent
of the length. Tanner's graph description of local constraints
\cite{Tanner} and the use of expansion in coding theory
\cite{SipserSpielman} connect this local description with global
distance and efficient decoding.

Quantum error correction asks for subspaces of
$(\mathbb C^2)^{\otimes n}$ that protect information against errors on
few tensor factors, called qubits. A stabiliser code is the common
$+1$ eigenspace of commuting self-adjoint Pauli operators, its checks. The
Calderbank--Shor--Steane (CSS) construction
\cite{CalderbankShor,Steane} separates these into bit-flip and
phase-change checks, specified by binary spaces $S_X,S_Z$ satisfying
$S_X\perp S_Z$. If $H_X,H_Z$ are matrices with these row spaces,
this condition is $H_XH_Z^{\mathsf T}=0$.
A code space of dimension $2^K$ stores $K$ logical
qubits and has rate $K/n$. Its distance is the smallest support of an
undetectable Pauli error acting nontrivially on the stored information.
For a CSS code it is the minimum of the distances $d_X,d_Z$ for the
two Pauli types.
The quantum low-density parity-check (qLDPC) condition bounds both
check supports and the number of checks involving a qubit.
Section~2 recalls these definitions.

Asymptotically good qLDPC families, whose rates and relative
distances remain bounded below by positive constants as their lengths
increase, were constructed by Panteleev--Kalachev
\cite{PanteleevKalachev} and Leverrier--Z\'emor
\cite{LeverrierZemorQTC}. Linear-time decoders were subsequently
obtained in \cite{DinurHsiehLinVidick,LeverrierZemorDecode}.
Quantum Tanner codes combine short tensor-product codes with square
complexes. Mostad--Rosnes--Lin \cite{MostadRosnesLin} extended this
construction to labelled local views and general square complexes,
including asymptotically good non-Cayley families.

In this paper we develop the square construction on higher-dimensional digraphs and
directional cube complexes, and give an unconditional arithmetic
construction from quaternionic congruence quotients, using notions introduced 
in \cite{LarsenVdovina} and \cite{RungtanapiromStixVdovina}. The directional
generating sets will act by left and right multiplication. These actions
give explicit square coordinates, strict Cartesian framings, and
directional Ramanujan spectra. Robust component codes then define
compatible local checks throughout the arithmetic family.

The general theory allows charts to change along an edge and
component codes to depend on the vertex. A compatibility condition
specifies their transport. We give a direct spectral version of the
minimum-line-norm and mismatch arguments of Leverrier--Z\'emor with
these coordinate changes retained. A top-dimensional construction
uses corner selectors to obtain commuting checks and explicit
dimension and sparsity bounds in every dimension.

The square construction places one qubit on each square of a
quadripartite complex, with vertex classes $V_{ij}$,
$i,j\in\{0,1\}$. Around a vertex, the incident squares form a
Cartesian $\Delta\times\Delta$ array. Mixed two-step paths in the
two directions complete uniquely to squares. Tensor products of
component codes prescribe checks at one pair of opposite corner
types; tensor products of their duals prescribe checks of the other
Pauli type at the remaining corners.

Adjacent vertices describe a shared row or column in possibly
different coordinates. A compatible component datum requires the
coordinate permutation to transport the relevant code to the code
at the other endpoint. This makes the orthogonality argument well
defined without a global labelling. Following coordinate changes
around a closed transverse path gives a permutation, called
\emph{holonomy}. Compatibility requires the component code to be
invariant under these permutations. Section~4 gives an exact
holonomy criterion and constructs compatible data by transporting
invariant component codes from chosen base vertices.

For the distance theorem, which is the first main result of the current work, 
each component code and its dual has
relative distance at least $\delta$, and both pairs satisfy a
product-expansion estimate with constant $\kappa$. This estimate
controls cancellation between codeword rows and columns; see
Definition~\ref{def:spectral-robustness}.
The geometric hypothesis is spectral. Each directional bipartite
graph has degree $\Delta$, and each diagonal graph has degree
$\Delta^2$. The bounds below concern their biadjacency matrices
on the full zero-sum subspaces of the corresponding type classes.

\begin{maintheorem}[Spectral distance, decoding, and confinement]
\label{main:spectral}
Fix $\delta,\kappa\in(0,1]$. For every sufficiently large fixed
$\Delta$, there are constants $\eta,\gamma,\chi>0$ with the
following property. Let a quadripartite square complex have
$|V_{ij}|=M$, Cartesian $\Delta\times\Delta$ square neighborhoods,
and unique mixed square completion. Suppose it has a compatible,
uniformly two-sided $(\delta,\kappa)$-robust component datum.
Assume that the nontrivial singular values of every directional
biadjacency matrix are at most $2\sqrt\Delta$. The diagonal
biadjacency matrices then have nontrivial singular values at
most $4\Delta$.

The square CSS code, of length $n=M\Delta^2$, has
\[
 d_X,d_Z\geq\eta n.
\]
Given the exact local syndromes, a sequential decoder corrects each
Pauli component of reduced weight less than $\gamma n$ in $O(n)$
indexed word operations for fixed local data. For the prescribed local check
matrices,
\[
 \operatorname{wt}(H_Ze^{\mathsf T})
 \geq\chi\min_{s\in S_X}\operatorname{wt}(e+s)
\]
whenever the reduced weight on the right is less than $\gamma n$;
the dual statement holds for $H_X$.
One may take
\[
 \eta=\frac{\delta^2\kappa^2}{1024\Delta},\qquad
 \gamma=\frac{\delta^2\kappa^2}{2^{18}\Delta},\qquad
 \chi=\frac{\kappa}{\Delta^2(\kappa+2)}.
\]
An explicit sufficient lower bound on $\Delta$ is given in
Section~\ref{sec:spectral-transfer}.
\end{maintheorem}

Errors differing by a stabiliser act in the same way on the code;
their reduced weight is the minimum Hamming weight in the corresponding
stabiliser coset. The decoder receives the exact local syndrome
blocks. Its algorithm is the sequential mismatch decoder of
\cite{LeverrierZemorDecode}. We give the spectral reduction argument
for compatible local data, including the estimates needed to
transport line fields between different charts. The proof uses
the expander mixing inequality on directional and diagonal graphs.

With component rates $r_A,r_B$, the dimension estimate is
\[
 \frac Kn\geq1-2r_Ar_B-2(1-r_A)(1-r_B).
\]
Consequently, a family satisfying Theorem~\ref{main:spectral}
and having a positive lower bound on the displayed expression is
asymptotically good. The constants and local degrees are fixed as
the length grows.

Quaternionic lattices supply spectral inputs for this theorem.
The function-field complexes of Rungtanapirom--Stix--Vdovina
\cite{RungtanapiromStixVdovina} have commuting directional
adjacency operators. At the prime levels selected below, each
direction is a connected non-bipartite Ramanujan graph of degree
$q+1$. The opposite-corner biadjacency matrices are products of
two directional operators, and hence have nontrivial singular
values at most $4q$.

For directional generating sets $A_P,B_P$ on the finite quotient
$G_P$, form four copies of $G_P$ and give the square indexed by
$(g,a,b)$ the corners
\[
 g_{00},\qquad (ag)_{01},\qquad (gb)_{10},\qquad (agb)_{11}.
\]
The four inverse charts in~\eqref{reglue:charts} give this square
the same labels $(a,b)$ at each corner. All transverse transitions
are the identity, so any fixed pair of component codes gives
compatible data. Each directional graph is a bipartite Cayley
graph with the arithmetic Ramanujan bound, and the diagonal
operators are products of the commuting left and right actions.
Proposition~\ref{reglue:product-quotient} realizes the complex as a
free diagonal quotient of a product of two bipartite Cayley graphs.

This is a quaternionic realization of the four-type
Leverrier--Z\'emor left--right construction
\cite{LeverrierZemorQTC,LeverrierZemorDecode}. The strict framing
allows a single pair of robust component codes to be used throughout
the congruence family. The resulting families have the following
parameters and construction bounds.

\begin{maintheorem}[Quaternionic quantum Tanner families]
\label{main:arithmetic}
Fix a prime $p$ and $R\in(0,1)$. There exist a power $q=p^e$,
constants $\eta,\gamma,\chi>0$, a positive integer $w$, a nonzero
polynomial $B_0\in\mathbb F_q[t]$, and an integer $m_0$ with the
following property. For every even $m\geq m_0$ and every monic
irreducible polynomial $P$ of degree $m$ with
$P\equiv1\pmod{B_0}$, two quaternionic directional generating
sets on
\[
 G_P=\operatorname{PSL}_2(\mathbb F_q[t]/(P))
\]
give a left--right square code with
\[
 n_P=(q+1)^2\frac{q^m(q^{2m}-1)}{\gcd(2,q^m-1)},\qquad
 K_P\geq Rn_P,\qquad d_P\geq\eta n_P.
\]
Every row and column of the prescribed check matrices has weight
at most $w$. The code has the decoder and confinement estimate
of Theorem~\ref{main:spectral}.
With the local data fixed, the sparse check matrices are
constructible deterministically in
$O(n_P\operatorname{polylog}n_P)$ bit operations, from either $P$
or its sufficiently large even degree $m$.
\end{maintheorem}

The characteristic $p$ belongs to the arithmetic field; the
quantum codes in Theorem~\ref{main:arithmetic} are binary. The
degree $q+1$ and the local codes may depend on $p$ and $R$.
Their choice is made once, before the prime level varies.
Lemma~\ref{reglue:local-selection} makes that choice a terminating
finite computation. The two component codes are chosen independently
with complementary dimensions, giving the stated positive rate.
After this fixed preprocessing, the construction bound applies to
the complete sparse check lists and incidence tables.

The principal advantage of the arithmetic construction is that the
local code choice and the congruence level can be handled
independently. Strict Cartesian coordinates make a fixed robust
pair compatible at every level, while the arithmetic generating
sets supply uniform spectral estimates. Thus one finite local
selection yields an explicit infinite family with a prescribed
rate, linear distance, and the same decoding guarantees throughout
the family. The labels $(g,a,b)$ also give direct access to the
qubits and their incident checks, which supports both sparse
matrix assembly and sequential decoding.

The transport formulation provides a further useful feature.
The spectral proof applies to vertex-dependent component codes
in changing Cartesian charts, using the natural coordinate
transports of the square complex. In higher dimensions, commuting
directional operators express the diagonal spectra as products,
making the spectral input explicit in terms of the individual
directions.

The second part of the paper places qubits on top-dimensional
cubes. Higher-dimensional digraphs \cite{LarsenVdovina} encode
the compatible systems of coloured squares, while the full type
lift distinguishes the $2^d$ corner types of a $d$-cube. We
prescribe tensor checks at selected types. Excluding antipodal
pairs of opposite Pauli type ensures commutation and gives
dimension and sparsity bounds in every dimension. When all
selected types share one coordinate, a fiber decomposition
sharpens the dimension estimate. The canonical families on
$T_6^3$ and $T_4\times T_6\times T_8$ have block lengths $216N$
and $192N$, with dimension bounds $156N+2$ and $154N+2$,
respectively.

The contents of the paper are as follows: Sections~2--6 introduce the coding and square-complex data and
prove commutation, dimension, and sparsity bounds. Section~7
develops the top-dimensional construction and its fiberwise
dimension estimates; Section~8 gives the quaternionic examples.
Sections~9--10 describe special cases and the directional spectra.
Sections~11--12 prove the spectral distance and decoding results
and their arithmetic applications. Sections~13--14 give the
construction algorithms and their complexity.

\section{Classical, Tanner, and CSS codes}
\label{sec:classical-tanner-css}

Classical codes and check spaces are vector spaces over $\mathbb F_2$. If $\Omega$ is a finite set, then
$\mathbb F_2^\Omega$ denotes the vector space of functions $\Omega\to\mathbb F_2$. Its standard bilinear form (or inner product) is
\[
 \langle x,y\rangle=\sum_{\omega\in\Omega}x(\omega)y(\omega)\in\mathbb F_2,
\]
with \(x,y\in \mathbb F_2^\Omega\). The Hamming weight of $x$ is $\operatorname{wt}(x)=|\{\omega:x(\omega)=1\}|$. We write \(|x|=\operatorname{wt}(x)\).

\subsection{Classical linear codes}
\label{subsec:classical-codes}
A binary linear code of length $n$ is a subspace
$C\leq\mathbb F_2^n$. Its dimension is denoted $k=\dim C$, and its minimum distance is
\[
 d(C)=\min\{|c|:0\ne c\in C\},
\]
with the convention $d(\{0\})=\infty$. Thus $C$ has parameters $[n,k,d(C)]$. Its
dual is
\[
 C^\perp=\{x\in\mathbb F_2^n:\langle x,c\rangle=0\text{ for every }c\in C\}.
\]
A generator matrix for $C$ is a matrix whose row space is $C$. A parity-check
matrix for $C$ is a matrix $H$ satisfying
\[
 C=\operatorname{Ker}H=\{x\in\mathbb F_2^n:Hx^{\mathsf T}=0\}.
\]
Equivalently, $\operatorname{Row}(H)=C^\perp$ when $H$ has full row rank. Neither a generator
matrix nor a parity-check matrix is intrinsically unique; uniqueness is obtained
after fixing a canonical row-reduced form and an ordering of the
coordinates.

The following elementary equivalence is the classical algebra behind the
CSS commutation condition.

\begin{lemma}
\label{lem:css-classical-orthogonality}
Let $C_X,C_Z\leq\mathbb F_2^n$, and let $H_X,H_Z$ be full-row-rank parity-check
matrices for them. The following are equivalent:
\begin{enumerate}
 \item[(i)] $C_X^\perp\subseteq C_Z$;
 \item[(ii)] $C_Z^\perp\subseteq C_X$;
 \item[(iii)] $H_XH_Z^{\mathsf T}=0$.
\end{enumerate}
\end{lemma}
\begin{proof}
Taking orthogonal complements exchanges the first two inclusions.
Moreover,
\[
 H_XH_Z^{\mathsf T}=0
 \quad\Longleftrightarrow\quad
 \operatorname{Row}(H_X)\perp\operatorname{Row}(H_Z)
 \quad\Longleftrightarrow\quad
 C_X^\perp\subseteq(C_Z^\perp)^\perp=C_Z.
\]
\end{proof}

\subsection{Tensor-product codes}
\label{subsec:tensor-codes}
Let $A$ and $B$ be finite sets. We identify $\mathbb F_2^{A\times B}$
with the space of $|A|\times|B|$ binary matrices. For $x\in\mathbb F_2^{A\times B}$, its $a$-row and
$b$-column are
\[
 R_a(x)=(x(a,b))_{b\in B}\in\mathbb F_2^B,
 \qquad C_b(x)=(x(a,b))_{a\in A}\in\mathbb F_2^A.
\]

\begin{definition}
\label{def:tensor-product-code}
For codes $C_A\leq\mathbb F_2^A$ and $C_B\leq\mathbb F_2^B$, their tensor-product
code is
\[
 C_A\otimes C_B=\{x\in\mathbb F_2^{A\times B}:
 C_b(x)\in C_A\ \forall b,\ R_a(x)\in C_B\ \forall a\}.
\]
Equivalently, it is the linear span of the pure tensors $u\otimes v$, where $(u\otimes v)(a,b)=
u(a)v(b)$, $u\in C_A$, and $v\in C_B$.
\end{definition}

\begin{lemma}
\label{lem:tensor-code-algebra}
Let $|A|=\Delta_A$, $|B|=\Delta_B$, $\dim C_A=k_A$, and $\dim C_B=k_B$.
Then
\begin{align}
 \dim(C_A\otimes C_B)&=k_Ak_B,\tag{2.1}\label{eq:tensor-dimension}\\
 (C_A\otimes C_B)^\perp
   &=C_A^\perp\otimes\mathbb F_2^B+\mathbb F_2^A\otimes C_B^\perp.\tag{2.2}\label{eq:tensor-dual-sum}
\end{align}
In particular,
\begin{equation}
 C_A^\perp\otimes C_B^\perp\subseteq(C_A\otimes C_B)^\perp.
 \tag{2.3}\label{eq:tensor-dual-inclusion}
\end{equation}
\end{lemma}
\begin{proof}
Tensor products of bases of $C_A$ and $C_B$ form a basis of $C_A\otimes C_B$,
proving~\eqref{eq:tensor-dimension}. Each summand on the right-hand side of~\eqref{eq:tensor-dual-sum} is orthogonal
to $C_A\otimes C_B$. Their intersection is $C_A^\perp\otimes C_B^\perp$, so the dimension of their sum is
\[
 \begin{aligned}
 &(\Delta_A-k_A)\Delta_B+\Delta_A(\Delta_B-k_B)
       -(\Delta_A-k_A)(\Delta_B-k_B)\\
 &\hspace{40mm}=\Delta_A\Delta_B-k_Ak_B,
 \end{aligned}
\]
which is the dimension of $(C_A\otimes C_B)^\perp$. This proves equality. The inclusion
\eqref{eq:tensor-dual-inclusion} follows immediately.
\end{proof}

\subsection{Classical Tanner codes}
\label{subsec:tanner-codes}
We use the standard Tanner-code terminology
originating in~\cite{Tanner}. Let $G=(W,Q)$ be a finite loopless multigraph
with vertex set $W$ and edge set $Q$. For $w\in W$, let $Q(w)$ be the set of
edges incident to $w$, with parallel edges distinguished. A local code at $w$
is a subspace $L_w\leq\mathbb F_2^{Q(w)}$.

\begin{definition}
\label{def:tanner-code}
The Tanner code determined by $G$ and the local codes
$(L_w)_{w\in W}$ is
\[
 \operatorname{Tan}(G,(L_w)_{w\in W})
 =\{c\in\mathbb F_2^Q:c|_{Q(w)}\in L_w\text{ for every }w\in W\}.
\]
If all neighbourhoods are identified with one coordinate set and all $L_w$ are
copies of one code $L$, we write $\operatorname{Tan}(G,L)$.
\end{definition}

Suppose $M_w\leq\mathbb F_2^{Q(w)}$ is a local check space. We extend each vector in $M_w$ by
zero outside $Q(w)$, and let $S$ be the span of all extended local checks. Then
\begin{equation}
 S^\perp=\operatorname{Tan}(G,(M_w^\perp)_{w\in W}).
 \tag{2.4}\label{eq:tanner-check-duality}
\end{equation}
This equality identifies the relation between a Tanner code and the rows of a global
parity-check matrix.

\subsection{CSS stabiliser codes}
\label{subsec:css-codes}
The CSS construction was introduced in~\cite{CalderbankShor,Steane}.
We use its stabiliser formulation, as in~\cite{Gottesman}.

Let $\mathcal H_n=(\mathbb C^2)^{\otimes n}$ with computational basis
$\{|x\rangle:x\in\mathbb F_2^n\}$. For $u,v\in\mathbb F_2^n$,
define
\[
 X(u)|x\rangle=|x+u\rangle,
 \qquad Z(v)|x\rangle=(-1)^{\langle v,x\rangle}|x\rangle.
\]
Then for all \(u,v\in \mathbb F_2^n\) we have
\begin{equation}
 X(u)Z(v)=(-1)^{\langle u,v\rangle}Z(v)X(u).
 \tag{2.5}\label{eq:pauli-commutation}
\end{equation}
Let $S_X,S_Z\leq\mathbb F_2^n$ satisfy $S_X\perp S_Z$. The associated CSS code is
\begin{equation}
 \mathcal Q(S_X,S_Z)=\{\psi\in\mathcal H_n:
 X(u)\psi=\psi\ \forall u\in S_X,\ Z(v)\psi=\psi\ \forall v\in S_Z\}.
 \tag{2.6}\label{eq:css-code}
\end{equation}

\begin{proposition}
\label{prop:css-parameters}
Put $r_X=\dim S_X$ and $r_Z=\dim S_Z$. The code~\eqref{eq:css-code} has
dimension
\[
 \dim_{\mathbb C}\mathcal Q(S_X,S_Z)=2^K,
 \qquad K=n-r_X-r_Z.
\]
Its $X$- and $Z$-distances are
\begin{align}
 d_X&=\min\{\operatorname{wt}(x):x\in S_Z^\perp\setminus S_X\},\tag{2.7}\label{eq:css-x-distance}\\
 d_Z&=\min\{\operatorname{wt}(z):z\in S_X^\perp\setminus S_Z\},\tag{2.8}\label{eq:css-z-distance}
\end{align}
with the minimum of an empty set interpreted as $\infty$. Its distance is $d=
\min(d_X,d_Z)$, and its parameters are written $[[n,K,d]]$.
\end{proposition}
\begin{proof}
Equation~\eqref{eq:pauli-commutation} and $S_X\perp S_Z$ imply that all stabilisers commute. The
operator
\[
 P=2^{-(r_X+r_Z)}\sum_{u\in S_X}\sum_{v\in S_Z}X(u)Z(v)
\]
is the orthogonal projection onto the space defined in~\eqref{eq:css-code}. Every summand $X(u)Z(v)$ other than the identity has trace zero, so
\[
 \operatorname{rank}P=\operatorname{tr}P=2^{n-r_X-r_Z}.
\]
The formulae \eqref{eq:css-x-distance}--\eqref{eq:css-z-distance} are the usual normaliser-minus-stabiliser description:
an $X$-type error commutes with all $Z$-checks precisely when its support vector
belongs to $S_Z^\perp$, and it acts trivially on the code precisely when it belongs to
$S_X$. The $Z$-case is symmetric.
\end{proof}

Equivalently, choose matrices $H_X,H_Z$ with row spaces $S_X,S_Z$. Then
$H_XH_Z^{\mathsf T}=0$, and
\[
 K=n-\operatorname{rank}H_X-\operatorname{rank}H_Z.
\]
Writing $C_X=\operatorname{Ker}H_X=S_X^\perp$ and $C_Z=\operatorname{Ker}H_Z=S_Z^\perp$, one obtains
\[
 d_X=\min\{\operatorname{wt}(x):x\in C_Z\setminus C_X^\perp\},
 \qquad d_Z=\min\{\operatorname{wt}(z):z\in C_X\setminus C_Z^\perp\}.
\]
A family is called asymptotically good if its block lengths tend to infinity and both
$K/n$ and $d/n$ are bounded away from zero.

\section{Higher-dimensional digraphs and their square lifts}
\label{sec:hd-square}

\subsection{Higher-dimensional digraphs}
\label{subsec:hd-digraphs}
We recall the finite combinatorial
definition from~\cite{LarsenVdovina} in a form adapted to the present construction.

\begin{definition}
\label{def:hd-digraph}
Let $k\geq2$. A finite $k$-dimensional digraph is a directed
graph
\[
 \Gamma=(V,E,o,t),\qquad E=E_1\sqcup\cdots\sqcup E_k,
\]
whose edges in $E_i$ are said to have colour $i$. Let $Y$ be the set of composable
two-paths whose edges have distinct colours. The additional datum is a
bijection $\varphi:Y\to Y$ with the following properties. Every $xy\in Y$ admits a
unique factorisation
\begin{equation}
 \varphi(xy)=y'x',\qquad\text{written }xy\sim y'x',
 \tag{3.1}\label{eq:hd-factorization}
\end{equation}
where $y'$ has the colour of $y$, $x'$ has the colour of $x$, and the two paths have
the same origin and terminus. Moreover, $\varphi^2=\operatorname{id}$. For three pairwise distinct
colours, the two ways of reversing the order of a composable three-path by
three adjacent applications of $\varphi$ give the same final path. Equivalently, the
adjacent factorisation operators satisfy the braid relation.
\end{definition}

The last condition is the cubic compatibility condition. It is vacuous for a
two-dimensional digraph. If $i\ne j$, the restriction of a $k$-dimensional digraph
to $E_i\sqcup E_j$ is therefore a two-dimensional digraph.

Fix two colours and denote their edge sets by $E_A$ and $E_B$. For a vertex $v$,
write $E_A^+(v)$ and $E_A^-(v)$ for the sets of outgoing and incoming $A$-edges, and
similarly for colour $B$.

\begin{definition}
\label{def:regular-rigid}
Let $\Delta_A,\Delta_B$ be positive integers. The two-coloured
digraph is $(\Delta_A,\Delta_B)$-regular if, at every vertex,
\[
 |E_A^+(v)|=|E_A^-(v)|=\Delta_A,
 \qquad |E_B^+(v)|=|E_B^-(v)|=\Delta_B.
\]
A factorisation square is a relation
\begin{equation}
 ab\sim b'a'
 \tag{3.2}\label{eq:factorization-square}
\end{equation}
with $a,a'\in E_A$ and $b,b'\in E_B$. It has four corners
\[
 \begin{aligned}
 v&=o(a)=o(b'),& u&=t(a)=o(b),\\
 w&=t(b')=o(a'),& z&=t(b)=t(a').
 \end{aligned}
\]
The digraph is right rigid if, for every $v$, the map sending the square~\eqref{eq:factorization-square}
with bottom-left corner $v$ to $(a,b')$ is a bijection onto $E_A^+(v)\times E_B^+(v)$. It is
left rigid if, for every $z$, the map sending a square with top-right corner $z$ to
$(a',b)$ is a bijection onto $E_A^-(z)\times E_B^-(z)$.
\end{definition}

Thus rigidity says that every bottom-left, respectively top-right, corner
made from two colours is completed by a unique factorisation square. The
higher-dimensional digraphs obtained from cube complexes in~\cite{LarsenVdovina} are left and
right rigid.

\subsection{The quadripartite square lift}
\label{subsec:square-lift}
Let $\Gamma$ be a finite $(\Delta_A,\Delta_B)$-regular, left and
right rigid two-coloured digraph as in Definition~\ref{def:regular-rigid},
with nonempty vertex set $V$. We now separate the four roles that a
base vertex can play in a square. The following construction was motivated by \cite{LeverrierZemorQTC} and \cite{LeverrierZemorDecode}.

\begin{construction}[Quadripartite square lift]
\label{con:square-lift}
Take four copies
\[
 \begin{aligned}
 V_{00}&=V\times\{00\},&V_{01}&=V\times\{01\},\\
 V_{10}&=V\times\{10\},&V_{11}&=V\times\{11\}.
 \end{aligned}
\]
For each factorisation square $q=(ab\sim b'a')$ with corners $(v,u,w,z)$, attach
a combinatorial square
\begin{equation}
 \begin{tikzpicture}[baseline=(v.base),>=stealth]
 \node (v) at (0,0) {$v_{00}$};
 \node (u) at (1.8,0) {$u_{01}$};
 \node (w) at (0,1.35) {$w_{10}$};
 \node (z) at (1.8,1.35) {$z_{11}$};
 \draw[->] (v) -- node[below] {$a$} (u);
 \draw[->] (v) -- node[left] {$b'$} (w);
 \draw[->] (w) -- node[above] {$a'$} (z);
 \draw[->] (u) -- node[right] {$b$} (z);
 \end{tikzpicture}
 \tag{3.3}\label{eq:square-lift-diagram}
\end{equation}
Let $Q$ be the set of these squares. The associated \emph{diagonal} graphs are determined by
\[
 G_0:=(V_{00}\sqcup V_{11},Q),\qquad G_1:=(V_{01}\sqcup V_{10},Q),
\]
where $q$ is an edge from $v_{00}$ to $z_{11}$ in $G_0$ and from $u_{01}$ to $w_{10}$ in $G_1$.
\end{construction}

Multiple edges are allowed in the diagonal graphs. This causes no difficulty
for Tanner codes because the qubits are indexed by the square set $Q$, not
merely by pairs of endpoints.

\begin{proposition}[Local Cartesian neighbourhoods]
\label{prop:local-cartesian}
For the square lift of Construction~\ref{con:square-lift} and each
lifted vertex $x$, the incident square set $Q(x)$ has a natural
Cartesian description
\begin{equation}
 \begin{array}{c|c|c|c}
 x&\mathsf A_x&\mathsf B_x&Q(x)\longrightarrow\mathsf A_x\times\mathsf B_x\\\hline
 v_{00}&E_A^+(v)&E_B^+(v)&q\longmapsto(a,b')\\
 u_{01}&E_A^-(u)&E_B^+(u)&q\longmapsto(a,b)\\
 w_{10}&E_A^+(w)&E_B^-(w)&q\longmapsto(a',b')\\
 z_{11}&E_A^-(z)&E_B^-(z)&q\longmapsto(a',b).
 \end{array}
 \tag{3.4}\label{eq:local-cartesian}
\end{equation}
Each map in~\eqref{eq:local-cartesian} is a bijection. Consequently $G_0$ and $G_1$ are $\Delta_A\Delta_B$-regular
and
\begin{equation}
 |Q|=|V|\Delta_A\Delta_B.
 \tag{3.5}\label{eq:square-count}
\end{equation}
\end{proposition}
\begin{proof}
For $V_{00}$ and $V_{11}$, the assertions are precisely right and left rigidity. At
$u_{01}$, every pair consisting of an incoming $A$-edge $a$ and an outgoing $B$-edge $b$
is a composable path $ab$ and hence belongs to a unique factorisation square.
The argument at $w_{10}$ is the same for the path $b'a'$. Thus all four maps are
bijective.

Every square has exactly one vertex in each of the four parts, so every
vertex of either diagonal graph has degree $\Delta_A\Delta_B$. Counting squares at the
vertices of $V_{00}$ gives~\eqref{eq:square-count}.
\end{proof}

\begin{remark}
The four-copy lift records the four corner positions of each square
while retaining the base vertex coordinates. Its Cartesian charts are
therefore determined directly by the factorisation data.
\end{remark}

\subsection{Lines and transition permutations}
\label{subsec:line-transitions}
The square lift of Construction~\ref{con:square-lift} has two copies
of every base $A$-edge and two copies of every base $B$-edge. An $A$-side joins $V_{00}$ to $V_{01}$
or $V_{10}$ to $V_{11}$; a $B$-side joins $V_{00}$ to $V_{10}$ or $V_{01}$ to $V_{11}$.

Let $e$ be a lifted side with endpoints $x$ and $y$. The set of squares containing
$e$ is denoted $Q(e)$. In the Cartesian chart at either endpoint, $Q(e)$ is a
coordinate line. More precisely:
\begin{itemize}
 \item if $e$ is an $A$-side, the $\mathsf A$-coordinate is fixed and the $\mathsf B$-coordinate varies;
 \item if $e$ is a $B$-side, the $\mathsf B$-coordinate is fixed and the $\mathsf A$-coordinate varies.
\end{itemize}
Since the same squares form the line at both endpoints, the two charts induce
bijections
\begin{equation}
 \tau_e^B:\mathsf B_x\longrightarrow\mathsf B_y\quad(e\text{ an }A\text{-side}),
 \qquad
 \tau_e^A:\mathsf A_x\longrightarrow\mathsf A_y\quad(e\text{ a }B\text{-side}).
 \tag{3.6}\label{eq:transition-maps}
\end{equation}
We refer to these maps as the \emph{local coordinate transitions}. Their compositions
along transverse paths describe transport between the Cartesian charts;
closed paths give the holonomy permutations studied in Section~4.

\section{Compatible component codes}
\label{sec:compatible-component-codes}

Throughout this section, let $\Gamma$ be a finite two-dimensional
digraph with colours $A,B$ in the sense of
Definition~\ref{def:hd-digraph}, with nonempty vertex set $V$.
Assume that $\Delta_A,\Delta_B$ are positive integers and that
$\Gamma$ is $(\Delta_A,\Delta_B)$-regular and left and right rigid
as in Definition~\ref{def:regular-rigid}.
We use its quadripartite square lift from
Construction~\ref{con:square-lift}, with square set $Q$ and vertex
parts $V_{00},V_{01},V_{10},V_{11}$. For every lifted vertex $x$,
Proposition~\ref{prop:local-cartesian} gives the Cartesian chart
\[
 Q(x)\cong\mathsf A_x\times\mathsf B_x,
 \qquad |\mathsf A_x|=\Delta_A,\quad
 |\mathsf B_x|=\Delta_B.
\]
The coordinate sets are those of~\eqref{eq:local-cartesian}.
For a lifted side $e$ with endpoints $x,y$, we use the transition
bijections $\tau_e^A,\tau_e^B$ of~\eqref{eq:transition-maps},
defined by identifying the two descriptions of the line $Q(e)$
in Section~\ref{subsec:line-transitions}.

For finite sets $S,T$ and a bijection $\tau:S\to T$, let
\[
 P_\tau:\mathbb F_2^S\longrightarrow\mathbb F_2^T,
 \qquad (P_\tau f)(t)=f(\tau^{-1}(t))
\]
be the induced change of coordinates. Its inverse is the
\emph{pullback} $\tau^*:\mathbb F_2^T\to\mathbb F_2^S$,
given by $\tau^*g=g\circ\tau$.
The map $P_\tau$ preserves the standard inner product. Thus, for
every code $C\leq\mathbb F_2^S$,
\[
 P_\tau(C^\perp)=(P_\tau C)^\perp.
\]

\begin{definition}[Compatible code datum]
\label{def:compatible-code-datum}
Let $\Gamma$ and its square lift satisfy the assumptions above.
A \emph{compatible component-code datum} consists of codes
\[
 \mathcal A_x\leq\mathbb F_2^{\mathsf A_x},\qquad
 \mathcal B_x\leq\mathbb F_2^{\mathsf B_x}
 \qquad
 (x\in V_{00}\sqcup V_{01}\sqcup V_{10}\sqcup V_{11})
\]
with the following properties:
\begin{enumerate}
 \item[(a)] The dimensions $\dim\mathcal A_x$ and
 $\dim\mathcal B_x$ are independent of $x$; denote their common
 values by $k_A$ and $k_B$, respectively.
 \item[(b)] For every lifted $A$-side $e$ with endpoints $x,y$,
 \[
  P_{\tau_e^B}(\mathcal B_x)=\mathcal B_y.
 \]
 \item[(c)] For every lifted $B$-side $e$ with endpoints $x,y$,
 \[
  P_{\tau_e^A}(\mathcal A_x)=\mathcal A_y.
 \]
\end{enumerate}
\end{definition}

Regularity fixes the two component lengths $\Delta_A,\Delta_B$;
condition~(a) requires uniform dimensions as well. In particular,
$0\leq k_A\leq\Delta_A$ and $0\leq k_B\leq\Delta_B$.
Only the component code in the varying direction is transported
across a side. This is the compatibility needed by the row and
column orthogonality argument in the next section. Reversing the
direction in which a side is traversed replaces its transition by
the inverse, so the conditions do not depend on that choice.

\begin{definition}[Framing]
\label{def:cartesian-framing}
Let $\Gamma$ and its square lift satisfy the assumptions of this
section. A \emph{global Cartesian framing} consists of finite sets
$A,B$, with $|A|=\Delta_A$ and $|B|=\Delta_B$, and bijections
\[
 \lambda_x^A:\mathsf A_x\longrightarrow A,
 \qquad
 \lambda_x^B:\mathsf B_x\longrightarrow B
 \qquad
 (x\in V_{00}\sqcup V_{01}\sqcup V_{10}\sqcup V_{11}).
\]
For a lifted side $e$ with endpoints $x,y$, the induced
permutation of the varying labels is
\[
 \begin{aligned}
  \pi_e^B&=\lambda_y^B\circ\tau_e^B\circ(\lambda_x^B)^{-1}
       &&\text{if $e$ is an $A$-side},\\
  \pi_e^A&=\lambda_y^A\circ\tau_e^A\circ(\lambda_x^A)^{-1}
       &&\text{if $e$ is a $B$-side}.
 \end{aligned}
\]
The framing is \emph{strict} if every such permutation is the
identity.

For a code $C\leq\mathbb F_2^S$, its group of coordinate
automorphisms is
\[
 \operatorname{Aut}(C)=
 \{\pi\in\operatorname{Sym}(S):P_\pi(C)=C\},
\]
where $\operatorname{Sym}(S)$ is the group of permutations of $S$.
Fixed codes $C_A\leq\mathbb F_2^A$ and
$C_B\leq\mathbb F_2^B$ are said to be \emph{framing compatible} if
$\pi_e^B\in\operatorname{Aut}(C_B)$ for every lifted $A$-side
and $\pi_e^A\in\operatorname{Aut}(C_A)$ for every lifted $B$-side.
For every lifted vertex $x$, their pullbacks are the component codes
\[
 \begin{aligned}
  \mathcal A_x&=(\lambda_x^A)^*C_A
    =\{f\circ\lambda_x^A:f\in C_A\},\\
  \mathcal B_x&=(\lambda_x^B)^*C_B
    =\{g\circ\lambda_x^B:g\in C_B\}.
 \end{aligned}
\]
\end{definition}

For framing-compatible codes, these pullbacks form a compatible
datum in the sense of Definition~\ref{def:compatible-code-datum}. Their dimensions are
$k_A=\dim C_A$ and $k_B=\dim C_B$. If $e$ is an $A$-side,
then the definition of $\pi_e^B$ gives
\[
 P_{\tau_e^B}\bigl((\lambda_x^B)^*C_B\bigr)
   =(\lambda_y^B)^*P_{\pi_e^B}(C_B)
   =(\lambda_y^B)^*C_B.
\]
The same calculation with $A$ in place of $B$ proves compatibility
across every $B$-side. Thus a strict framing permits arbitrary
choices of $C_A,C_B$. More generally, framing-compatible codes
give compatible data through the same pullback construction. 

\subsection{Transverse holonomy and compatible codes}
\label{subsec:transverse-holonomy}

Compatibility can be described intrinsically by the permutations
obtained from closed paths in one direction. Let $H$ be a connected
component of the graph formed by the lifted $B$-sides. For a path
$p=e_1\cdots e_r$ from $x$ to $y$ in $H$, by composing the transverse
transitions one obtains
\[
 \tau_p^A=\tau_{e_r}^A\circ\cdots\circ\tau_{e_1}^A:
 \mathsf A_x\longrightarrow\mathsf A_y.
\]
For a reversed edge we use the inverse transition. At a root  $x$ we set
\[
 \operatorname{Hol}_A(H,x)=
 \{\tau_p^A:p\text{ is a closed path in }H\text{ based at }x\}
 \leq\operatorname{Sym}(\mathsf A_x).
\]
Define $\operatorname{Hol}_B(H',y)$ in the same way for components
$H'$ of the graph formed by the lifted $A$-sides. Changing a root
conjugates the corresponding holonomy group by a path transition.

\begin{proposition}[Holonomy criterion]
\label{prop:holonomy-criterion}
Fix a component $H$ of the $B$-side graph and a root $x$. Then compatible
assignments of $A$-component codes on $H$ are in bijection with the
binary subspaces $C\leq\mathbb F_2^{\mathsf A_x}$ satisfying
\[
 P_h(C)=C\text{ for all } h\in\operatorname{Hol}_A(H,x).
\]
The assignment associated to $C$ is \(
 \mathcal A_y=P_{\tau_p^A}(C)\) whenever \(
  p:x\longrightarrow y\) is a path from \(x\) to \(y\). 
 
The analogous statement holds for $B$-component codes on components
of the $A$-side graph. Consequently, a compatible datum is obtained
by choosing such invariant codes on all transverse components,
with the uniform dimensions required in
Definition~\ref{def:compatible-code-datum}.
\end{proposition}

\begin{proof}
For a compatible assignment, successive applications of the
compatibility condition along a path give
$\mathcal A_y=P_{\tau_p^A}(\mathcal A_x)$. For a closed path this
implies invariance of $\mathcal A_x$ under its transition.
Conversely, suppose that $C$ is invariant under the holonomy group.
Two paths from $x$ to $y$ differ, after reversing one of them, by a
closed path based at $x$. Their transports therefore give the same
code at $y$. Appending a single edge to a path proves compatibility
across that edge. The two constructions are inverse to each other.
The argument with the directions interchanged is identical.
\end{proof}

The proposition constructs compatible data by choosing invariant
codes at roots and transporting them through the transverse
components. For the spectral distance and decoding theorem, choose
these codes with uniform two-sided distance and product-expansion
bounds at every local Cartesian chart.

\begin{corollary}[Criterion for strict framing]
\label{cor:strict-framing-holonomy}
A strict Cartesian framing exists if and only if all the groups
$\operatorname{Hol}_A(H,x)$ and
$\operatorname{Hol}_B(H',y)$ are trivial.
\end{corollary}

\begin{proof}
Under a strict framing, the labels of a transported coordinate do
not change along any path, so every closed-path transition is the
identity. Conversely, choose labels at one root of every transverse
component and transport them along paths. Trivial holonomy makes
the resulting labels independent of the path.  This can be done separately
for the two coordinate families.
\end{proof}

More generally, Proposition~\ref{prop:holonomy-criterion} permits
nontrivial holonomy when it acts by coordinate automorphisms of the
chosen component code. A strict framing gives compatible data for
every fixed pair of component codes.

\subsection{Canonical compatible data}

The following standard codes give a canonical datum without choosing a framing.

\begin{definition}[Repetition and even-parity codes]
\label{def:repetition-even}
For a finite nonempty set $S$, the \emph{repetition code} and the
\emph{even-parity code} are
\[
 \operatorname{Rep}(S)=\langle\mathbf1_S\rangle,
 \qquad
 \operatorname{Even}(S)=
 \{f\in\mathbb F_2^S:\textstyle\sum_{s\in S}f(s)=0\}.
\]
Here $\mathbf1_S$ is the constant function with value $1$.
The repetition code consists of the two constant vectors, and
the even-parity code consists of the vectors of even Hamming
weight. These codes have dimensions $1$ and $|S|-1$, respectively,
and satisfy
\[
 \operatorname{Rep}(S)^\perp=\operatorname{Even}(S),
 \qquad
 \operatorname{Even}(S)^\perp=\operatorname{Rep}(S).
\]
Both are invariant under every permutation of $S$.
\end{definition}

\begin{lemma}[Canonical compatible datum]
\label{lem:canonical-code-datum}
Let $\Gamma$ be a finite $(\Delta_A,\Delta_B)$-regular, left and
right rigid two-dimensional digraph with nonempty vertex set and
$\Delta_A,\Delta_B>0$. For every vertex
$x\in V_{00}\sqcup V_{01}\sqcup V_{10}\sqcup V_{11}$ of its
quadripartite square lift, the assignments
\[
 \mathcal A_x=\operatorname{Rep}(\mathsf A_x),\qquad
 \mathcal B_x=\operatorname{Even}(\mathsf B_x)
\]
form a compatible component-code datum with
$k_A=1$ and $k_B=\Delta_B-1$.
The assignments
$\mathcal A_x=\operatorname{Even}(\mathsf A_x)$ and
$\mathcal B_x=\operatorname{Rep}(\mathsf B_x)$ for every such $x$
also form a compatible datum, with
$k_A=\Delta_A-1$ and $k_B=1$.
\end{lemma}

\begin{proof}
For any bijection $\tau:S\to T$ of finite nonempty sets,
\[
 P_\tau\mathbf1_S=\mathbf1_T,
 \qquad
 \sum_{t\in T}(P_\tau f)(t)
   =\sum_{t\in T}f(\tau^{-1}(t))
   =\sum_{s\in S}f(s).
\]
Consequently
\[
 P_\tau\operatorname{Rep}(S)=\operatorname{Rep}(T),
 \qquad
 P_\tau\operatorname{Even}(S)=\operatorname{Even}(T).
\]
For a lifted $A$-side $e$ with endpoints $x,y$, this gives
\[
 P_{\tau_e^B}(\mathcal B_x)
   =P_{\tau_e^B}\operatorname{Even}(\mathsf B_x)
   =\operatorname{Even}(\mathsf B_y)=\mathcal B_y.
\]
For a lifted $B$-side it gives
\[
 P_{\tau_e^A}(\mathcal A_x)
   =P_{\tau_e^A}\operatorname{Rep}(\mathsf A_x)
   =\operatorname{Rep}(\mathsf A_y)=\mathcal A_y.
\]
The dimensions are uniformly $1$ and $\Delta_B-1$ because
$|\mathsf A_x|=\Delta_A$ and $|\mathsf B_x|=\Delta_B$ at every
lifted vertex. This verifies all three conditions of
Definition~\ref{def:compatible-code-datum}. Interchanging
repetition and even-parity in the same formulas proves the
second assertion and its stated dimensions.
\end{proof}

\section{The quantum code}
\label{sec:square-quantum}

Let $\Gamma$ be a finite $(\Delta_A,\Delta_B)$-regular left/right-rigid
two-coloured HD-digraph, with colours $A$ and $B$, nonempty vertex
set, and $\Delta_A,\Delta_B\geq1$. Take its quadripartite
square lift from Construction~\ref{con:square-lift}, and retain the square
set $Q$, the four vertex classes $V_{ij}$, and the local Cartesian charts
of Proposition~\ref{prop:local-cartesian}.  Fix a compatible component-code
datum $(\mathcal A_x,\mathcal B_x)_x$ as in
Definition~\ref{def:compatible-code-datum} of
Section~\ref{sec:compatible-component-codes}.

Each square will carry one qubit.  Group the vertices according to the
two diagonals of a square:
\[
 V_0=V_{00}\sqcup V_{11},\qquad V_1=V_{01}\sqcup V_{10}.
\]
Thus $G_0=(V_0,Q)$ and $G_1=(V_1,Q)$ are the two diagonal graphs, with
the same edge set $Q$.  For $x\in V_0$, we use the chart
\eqref{eq:local-cartesian} to define the local $X$-check space
\begin{equation}
 L_X(x):=\mathcal A_x\otimes\mathcal B_x\leq\mathbb F_2^{Q(x)}.
 \tag{5.1}\label{eq:local-x-checks}
\end{equation}
For $y\in V_1$, we define the local $Z$-check space
\begin{equation}
 L_Z(y):=\mathcal A_y^\perp\otimes\mathcal B_y^\perp
       \leq\mathbb F_2^{Q(y)}.
 \tag{5.2}\label{eq:local-z-checks}
\end{equation}
For every lifted vertex $v$, let
$\iota_v:\mathbb F_2^{Q(v)}\to\mathbb F_2^Q$ extend a vector by zero
outside $Q(v)$.  The global check spaces are
\begin{equation}
 S_X=\sum_{x\in V_0}\iota_x L_X(x),\qquad
 S_Z=\sum_{y\in V_1}\iota_y L_Z(y).
 \tag{5.3}\label{eq:square-check-spaces}
\end{equation}

\begin{theorem}[CSS orthogonality]
\label{thm:square-css}
For every compatible component-code datum on the square lift described
above,
\[
 S_X\perp S_Z.
\]
Consequently the spaces in~\eqref{eq:square-check-spaces} define a binary
CSS code on the qubit set $Q$.
\end{theorem}

\begin{proof}
It is enough to prove that $\sigma=\iota_x u$ and $\zeta=\iota_y v$ are
orthogonal whenever $x\in V_0$, $y\in V_1$, $u\in L_X(x)$, and
$v\in L_Z(y)$, since these extended local checks span $S_X$ and $S_Z$.

If $Q(x)\cap Q(y)=\varnothing$, their supports are disjoint and the
inner product is zero.  Otherwise, $x$ and $y$ occupy adjacent corners
of each common square.  Let $E(x,y)$ denote the set of lifted sides
joining them.  Each common square contains exactly one such side, so
\[
 Q(x)\cap Q(y)=\bigsqcup_{e\in E(x,y)}Q(e),\qquad
 \langle\sigma,\zeta\rangle
   =\sum_{e\in E(x,y)}\sum_{q\in Q(e)}\sigma(q)\zeta(q).
\]
This disjoint union also accounts for multiple lifted sides between
the same two vertices.  We prove that each inner sum vanishes.

Suppose first that $e$ is an $A$-side.  Its $\mathsf A$-coordinate is
fixed in both endpoint charts.  Let $u_e^x\in\mathbb F_2^{\mathsf B_x}$
and $v_e^y\in\mathbb F_2^{\mathsf B_y}$ be the two coordinate
descriptions of the restrictions of $u$ and $v$ to $Q(e)$.
The row characterisation of tensor-product codes gives
\[
 u_e^x\in\mathcal B_x,\qquad v_e^y\in\mathcal B_y^\perp.
\]
Take the transition $\tau_e^B:\mathsf B_x\to\mathsf B_y$ from the
chart at $x$ to the chart at $y$, using the inverse transition if
necessary.  Compatibility gives
$P_{\tau_e^B}(\mathcal B_x)=\mathcal B_y$.  Expressing both
restrictions in the coordinates at $y$ therefore yields
\[
 \sum_{q\in Q(e)}\sigma(q)\zeta(q)
   =\bigl\langle P_{\tau_e^B}u_e^x,v_e^y\bigr\rangle=0.
\]

If $e$ is a $B$-side, its $\mathsf B$-coordinate is fixed.  The column
restrictions now satisfy
\[
 u_e^x\in\mathcal A_x,\qquad v_e^y\in\mathcal A_y^\perp,
\]
where $u_e^x$ and $v_e^y$ are written in $\mathsf A_x$- and
$\mathsf A_y$-coordinates.  With the transition oriented from $x$
to $y$, compatibility gives
\[
 P_{\tau_e^A}(\mathcal A_x)=\mathcal A_y,
 \qquad
 \sum_{q\in Q(e)}\sigma(q)\zeta(q)
   =\bigl\langle P_{\tau_e^A}u_e^x,v_e^y\bigr\rangle=0.
\]
Summing over all common lines proves
$\langle\sigma,\zeta\rangle=0$.
\end{proof}

\begin{definition}
\label{def:square-quantum-code}
The \emph{quantum Tanner code of the HD-digraph datum} is
\[
 \mathcal Q(\Gamma;\mathcal A,\mathcal B)=\mathcal Q(S_X,S_Z),
\]
with $S_X,S_Z$ defined by~\eqref{eq:square-check-spaces}.  Choosing
bases of the local spaces and extending their vectors by zero gives
check matrices $H_X,H_Z$ with row spaces $S_X,S_Z$.  By
Theorem~\ref{thm:square-css}, they satisfy $H_XH_Z^{\mathsf T}=0$.
\end{definition}

The two classical codes entering this CSS construction are themselves
Tanner codes on the diagonal graphs.

\begin{proposition}[Constituent Tanner codes]
\label{prop:constituent-tanner}
Let
\[
 C_X=S_X^\perp=\operatorname{Ker}H_X,\qquad
 C_Z=S_Z^\perp=\operatorname{Ker}H_Z.
\]
Then
\begin{align}
 C_X&=\operatorname{Tan}\bigl(G_0,(L_X(x)^\perp)_{x\in V_0}\bigr),
       \tag{5.4}\label{eq:constituent-x}\\
 C_Z&=\operatorname{Tan}\bigl(G_1,(L_Z(y)^\perp)_{y\in V_1}\bigr).
       \tag{5.5}\label{eq:constituent-z}
\end{align}
Equivalently, their local codes are
\[
 (\mathcal A_x\otimes\mathcal B_x)^\perp\qquad\text{and}\qquad
 (\mathcal A_y^\perp\otimes\mathcal B_y^\perp)^\perp,
\]
respectively.
\end{proposition}

\begin{proof}
Restriction and extension by zero are adjoint for the standard binary
inner products: more precisely, for $v$ a lifted vertex,  $c\in\mathbb F_2^Q$ and 
$w\in\mathbb F_2^{Q(v)}$, we have
\[
 \langle c,\iota_v w\rangle
   =\sum_{q\in Q(v)}c(q)w(q)
   =\bigl\langle c|_{Q(v)},w\bigr\rangle.
\]
Since $S_X$ is the span of the extended local $X$-checks,
\[
 \begin{aligned}
 c\in C_X
 &\Longleftrightarrow
   \langle c,\iota_x u\rangle=0
       &&\text{for every }x\in V_0\text{ and }u\in L_X(x)\\
 &\Longleftrightarrow
   c|_{Q(x)}\in L_X(x)^\perp
       &&\text{for every }x\in V_0\\
 &\Longleftrightarrow
   c\in\operatorname{Tan}\bigl(G_0,(L_X(x)^\perp)_{x\in V_0}\bigr).
 \end{aligned}
\]
The final equivalence is the definition of a Tanner code: the edges
incident to $x$ in $G_0$ are precisely the squares in $Q(x)$.
For the local $Z$-checks, the same adjoint identity gives
\[
 \begin{aligned}
 c\in C_Z
 &\Longleftrightarrow
   \langle c,\iota_y v\rangle=0
       &&\text{for every }y\in V_1\text{ and }v\in L_Z(y)\\
 &\Longleftrightarrow
   c|_{Q(y)}\in L_Z(y)^\perp
       &&\text{for every }y\in V_1\\
 &\Longleftrightarrow
   c\in\operatorname{Tan}\bigl(G_1,(L_Z(y)^\perp)_{y\in V_1}\bigr).
 \end{aligned}
\]
Here the incident edges in $G_1$ are again indexed by $Q(y)$.
The equalities with the kernels of $H_X,H_Z$ follow because their
rows span $S_X,S_Z$, respectively.  Finally,
\eqref{eq:local-x-checks} and~\eqref{eq:local-z-checks} identify the
two local codes displayed in the proposition.
\end{proof}

\begin{remark}
The local inclusion
\[
 \mathcal A_y^\perp\otimes\mathcal B_y^\perp
       \subseteq(\mathcal A_y\otimes\mathcal B_y)^\perp
\]
from Lemma~\ref{lem:tensor-code-algebra}, specifically
\eqref{eq:tensor-dual-inclusion}, combines with compatibility to give
global CSS orthogonality. The coordinate transitions identify the row
or column restrictions of checks based at adjacent vertices, as in
Definition~\ref{def:compatible-code-datum} and the proof of
Theorem~\ref{thm:square-css}.
\end{remark}

\section{Dimension, rate, and the qLDPC property}
\label{sec:square-parameters}

Throughout this section, let $\Gamma$ be a finite
$(\Delta_A,\Delta_B)$-regular left/right-rigid two-coloured digraph
with nonempty vertex set $V$ and $\Delta_A,\Delta_B\geq1$.
Let $Q$ be the square set of Construction~\ref{con:square-lift},
and fix a compatible component-code datum as in
Definition~\ref{def:compatible-code-datum}, with common dimensions
$k_A$ and $k_B$. We consider the quantum code of
Definition~\ref{def:square-quantum-code} and the check spaces
$S_X,S_Z$ in~\eqref{eq:square-check-spaces}. Put
\[
 N=|V|,\qquad D=\Delta_A\Delta_B,\qquad n=|Q|=ND,
\]
where the last equality is~\eqref{eq:square-count}. Each of the
four type classes has $N$ vertices, so $|V_0|=|V_1|=2N$.

\begin{theorem}[Dimension and rate]
\label{thm:square-rate}
Under the preceding assumptions, the quantum code
$\mathcal Q(\Gamma;\mathcal A,\mathcal B)$ encodes $K$ logical
qubits, where
\begin{equation}
 K\geq ND-2N\bigl(k_Ak_B+(\Delta_A-k_A)(\Delta_B-k_B)\bigr).
 \tag{6.1}\label{eq:square-dimension-bound}
\end{equation}
With $r_A=k_A/\Delta_A$ and $r_B=k_B/\Delta_B$,
\begin{equation}
 \frac K n\geq 1-2r_Ar_B-2(1-r_A)(1-r_B).
 \tag{6.2}\label{eq:square-rate-bound}
\end{equation}
In particular, if $r_A=\rho$ and $r_B=1-\rho$, then
\begin{equation}
 \frac K n\geq(1-2\rho)^2.
 \tag{6.3}\label{eq:square-complementary-rate}
\end{equation}
\end{theorem}

\begin{proof}
Lemma~\ref{lem:tensor-code-algebra} gives
$\dim L_X(x)=k_Ak_B$ for every $x\in V_0$.
Extension by zero is injective, and the dimension of a sum of
subspaces is at most the sum of their dimensions. Thus
\[
 \dim S_X\leq\sum_{x\in V_0}\dim L_X(x)=2Nk_Ak_B.
\]
Similarly, for every $y\in V_1$,
$\dim\mathcal A_y^\perp=\Delta_A-k_A$ and
$\dim\mathcal B_y^\perp=\Delta_B-k_B$, so
\[
 \dim S_Z\leq\sum_{y\in V_1}\dim L_Z(y)
       =2N(\Delta_A-k_A)(\Delta_B-k_B).
\]
By Proposition~\ref{prop:css-parameters},
$K=n-\dim S_X-\dim S_Z$. Substituting the two bounds and
$n=ND$ proves~\eqref{eq:square-dimension-bound}. Dividing by
$ND$ gives~\eqref{eq:square-rate-bound}, and substituting
$r_B=1-r_A$ gives~\eqref{eq:square-complementary-rate}.
\end{proof}

The bound counts all displayed local checks and may be strict because
checks based at different vertices can be linearly dependent.

\begin{definition}
\label{def:quantum-ldpc}
A family of CSS codes is \emph{qLDPC} if it admits check
matrices $H_X,H_Z$ whose row weights and column weights are bounded
by constants independent of the block length.
\end{definition}

We note that the row and column weights may vary within these uniform bounds.

\begin{theorem}[qLDPC bounds]
\label{thm:square-ldpc}
Let $\Gamma$ and its compatible component-code datum satisfy the
assumptions of this section. At each $x\in V_0$, choose bases of
$\mathcal A_x$ and $\mathcal B_x$, and at each $y\in V_1$, choose
bases of $\mathcal A_y^\perp$ and $\mathcal B_y^\perp$.
Form $H_X$ and $H_Z$ by extending the resulting local elementary-tensor
basis vectors by zero to $Q$, as in
Definition~\ref{def:square-quantum-code}. Then every row has weight
at most $D$, and every qubit occurs in at most
\begin{equation}
 2k_Ak_B\quad X\text{-checks},\qquad
 2(\Delta_A-k_A)(\Delta_B-k_B)\quad Z\text{-checks}.
 \tag{6.4}\label{eq:square-column-bounds}
\end{equation}
Consequently, any family of these codes with fixed
$\Delta_A,\Delta_B$ and block length tending to infinity is
qLDPC.
\end{theorem}

\begin{proof}
Every displayed check is supported on one set $Q(x)$, which has
$D=\Delta_A\Delta_B$ elements by
Proposition~\ref{prop:local-cartesian}. Hence every row has weight
at most $D$. A square $q\in Q$ has exactly two corners in $V_0$
and two in $V_1$. At each $V_0$ corner there are $k_Ak_B$
displayed tensor-basis checks; all other local $X$-checks vanish
on $q$. Thus the column of $H_X$ indexed by $q$ has weight at most
$2k_Ak_B$. The same argument gives the stated bound for $H_Z$,
using $(\Delta_A-k_A)(\Delta_B-k_B)$ dual tensor-basis checks
at each $V_1$ corner. These are bounds on the prescribed matrices,
even if checks based at different vertices are linearly dependent.
Since $0\leq k_A\leq\Delta_A$ and
$0\leq k_B\leq\Delta_B$, fixed directional degrees bound all
row and column weights independently of $n$.
\end{proof}

The canonical datum of Lemma~\ref{lem:canonical-code-datum} yields
a particularly simple unconditional rate statement.

\begin{corollary}[Canonical positive-rate family]
\label{cor:canonical-square-rate}
For the square lift of $\Gamma$ as above, take, at every lifted
vertex $x$,
\[
 \mathcal A_x=\operatorname{Rep}(\mathsf A_x),\qquad
 \mathcal B_x=\operatorname{Even}(\mathsf B_x).
\]
Then
\begin{equation}
 \frac K n\geq1-\frac2{\Delta_A}-\frac2{\Delta_B}
       +\frac4{\Delta_A\Delta_B}
       =\left(1-\frac2{\Delta_A}\right)\left(1-\frac2{\Delta_B}\right).
 \tag{6.5}\label{eq:canonical-square-rate}
\end{equation}
Thus every infinite family of regular left/right-rigid two-coloured
HD-digraphs with fixed $\Delta_A,\Delta_B>2$ and $|V|\to\infty$
gives a positive-rate qLDPC family.
\end{corollary}

\begin{proof}
Lemma~\ref{lem:canonical-code-datum} gives compatibility and the
dimensions $k_A=1$ and $k_B=\Delta_B-1$.
Substituting these into~\eqref{eq:square-dimension-bound} and
dividing by $n=N\Delta_A\Delta_B$ gives
\eqref{eq:canonical-square-rate}. Its right-hand side is positive
when both directional degrees exceed two. The qLDPC statement
follows from Theorem~\ref{thm:square-ldpc}.
\end{proof}

\section{Top-dimensional quantum codes on cubical products}

The square construction has a direct extension to all dimensions once the
four corner classes of a square are replaced by the $2^d$ corner types of a
$d$-cube. We formulate the construction intrinsically for cube complexes
covered by products of trees. This is the form needed for the quaternionic
examples. Throughout this section $d\geq2$.

\subsection{Directional product cube complexes and the full type lift}

Let $[d]=\{1,\ldots,d\}$, and let $e_i$ denote the $i$th standard vector of
$\mathbb F_2^d$.

\begin{definition}[Directional product cube complex]
A \emph{directional product cube complex} of dimension $d$ is a finite pure
cube complex $X$ together with a direction in $[d]$ assigned to every edge.
On each cube, the labeling is constant on parallel edges and assigns distinct
labels to the different coordinate directions. The following local product
condition is also required. For every vertex $v$,
let $\mathsf A_i(v)$ be the set of germs at $v$ of edges in direction $i$. For
every subset $J\subseteq[d]$ and every choice of one germ
$a_j\in\mathsf A_j(v)$ for each $j\in J$, there is a unique germ at $v$ of a
$|J|$-cube whose edge germs in the directions of $J$ are the prescribed germs.
Here a cube germ remembers the chosen corner mapping to $v$; this convention
is essential for one-vertex quotients, where distinct corners of a cell may have
the same image.

The complex is \emph{$(\Delta_1,\ldots,\Delta_d)$-regular} if
\[
 |\mathsf A_i(v)|=\Delta_i\qquad(v\in X_0,\ i\in[d]).
\]
\end{definition}

The local product condition says that the link of each vertex is the
simplicial join of the $d$ discrete sets $\mathsf A_i(v)$. Every quotient of
\[
 T_{\Delta_1}\times\cdots\times T_{\Delta_d}
\]
by a group acting freely on cells and preserving the tree factors has this
structure. Here $T_\Delta$ denotes the $\Delta$-regular tree. The corresponding
cube-group formalism for groups acting simply transitively on products of
trees was first introduced by Vdovina in \cite{VdovinaYangBaxter}, in connection with
Drinfeld--Manin solutions of the Yang--Baxter equation.

A directional complex need not possess a globally consistent type on its
vertices. The following standard cover makes the type visible.

\begin{construction}[Full type lift]
For every $v\in X_0$ and $\epsilon\in\mathbb F_2^d$, introduce a vertex
$v_\epsilon$. For an oriented edge $a:v\to w$ of direction $i$ and every
$\epsilon$, introduce an oriented lift
$a_\epsilon:v_\epsilon\to w_{\epsilon+e_i}$, with the lift of the reverse
orientation identified with $a_\epsilon^{-1}$. The boundary of each cube of
$X$ lifts uniquely after one of its vertices has been lifted, and we attach
the corresponding lifted cube. The resulting cubical cover is denoted
\[
 \pi:\widehat X\longrightarrow X.
\]
It has a type map
\[
 \operatorname{type}:\widehat X_0\longrightarrow\mathbb F_2^d,\qquad
 \operatorname{type}(v_\epsilon)=\epsilon.
\]
\end{construction}

In the cubical-set terminology of \cite[Secs.~5.1--5.2]{RungtanapiromStixVdovina}, let $\square^d$ denote
the standard $d$-cube and let
\[
 \Delta^d=(\{\pm1\}^d)\backslash\square^d
\]
be the quotient that remembers directions but forgets vertex types. The
direction map $X\to\Delta^d$ identifies the cover above with the type-trivialising
pullback
\[
 \widehat X=X\times_{\Delta^d}\square^d.
\]
The lift can be disconnected; connectedness is not needed for the code. It
has exactly $|X_0|$ vertices of each type. Further let
\[
 \Omega_d(X)=\operatorname{Top}_d(\widehat X)
\]
be the set of geometric top-dimensional cubes of the type lift. For
$x\in\widehat X_0$, let $\Omega_d(x)$ be the set of top cubes containing $x$.

\begin{proposition}[Local boxes]
\label{prop:cubical-local-boxes}
Let $X$ be $(\Delta_1,\ldots,\Delta_d)$-regular and put
\[
 N=|X_0|,\qquad D=\prod_{i=1}^d\Delta_i.
\]
For every $x\in\widehat X_0$, the map
\begin{equation}
 \kappa_x:\Omega_d(x)\longrightarrow\prod_{i=1}^d\mathsf A_i(x),\qquad
 q\longmapsto(\text{the $i$-edge germ of $q$ at $x$})_{i=1}^d,
 \tag{7.1}
\end{equation}
is a bijection. Moreover,
\begin{equation}
 |\Omega_d(X)|=ND.
 \tag{7.2}
\end{equation}
\end{proposition}

\begin{proof}
The bijectivity of (7.1) is the local product condition with $J=[d]$.
Fix a type $\epsilon$. There are $N$ vertices of type $\epsilon$, every such
vertex lies in $D$ top cubes, and every top cube has exactly one vertex of type
$\epsilon$. Counting incidences with vertices of this one type proves (7.2).
\end{proof}

The directional spectral condition used below is the cubical analogue of
the Ramanujan bound for regular graphs.

\begin{definition}[Cubical Ramanujan]
Let $X$ be a finite $(\Delta_1,\ldots,\Delta_d)$-regular directional product cube
complex, and let $A_i(X)$ be its adjacency operator in direction $i$, acting
on complex-valued functions on $X_0$ and counting edges with multiplicity.
The complex $X$ is \emph{cubical Ramanujan} if, for every $i$, each eigenvalue
$\lambda$ of $A_i(X)$ satisfies either
\[
 \lambda=\pm\Delta_i
\]
(the trivial directional eigenvalues, when present) or
\[
 |\lambda|\leq2\sqrt{\Delta_i-1}.
\]
This is \cite[Def.~6.6]{RungtanapiromStixVdovina} with $\Delta_i=q_i+1$.
\end{definition}

The type lift does not change the absolute directional spectrum.

\begin{proposition}[Directional spectra of the type lift]
\label{prop:type-lift-spectra}
Let $A_i(X)$ be the adjacency operator in direction $i$ on
$\mathbb F_2^{X_0}$, or on $\mathbb C^{X_0}$ when discussing spectra.
Let $R_i$ be the permutation operator on functions on $\mathbb F_2^d$ induced
by $\epsilon\mapsto\epsilon+e_i$. Under the vertex identification
$\widehat X_0=X_0\times\mathbb F_2^d$,
\begin{equation}
 A_i(\widehat X)=A_i(X)\otimes R_i.
 \tag{7.3}
\end{equation}
Consequently the eigenvalues of $A_i(\widehat X)$ are the eigenvalues of
$A_i(X)$ and their negatives, with the appropriate multiplicities. In
particular, a cubical Ramanujan complex has a cubical Ramanujan full type lift.
\end{proposition}

\begin{proof}
An edge in direction $i$ changes the base vertex according to $A_i(X)$
and flips exactly the $i$th type bit. This is precisely (7.3). Since $R_i^2=1$,
its eigenvalues are $\pm1$, and the spectral assertion follows.
\end{proof}

\subsection{Transition maps and compatible component codes}

The Cartesian coordinates in (7.1) need not have globally fixed labels. Let
$e$ be a lifted edge of direction $h$ with endpoints $x,y$, and let $i\neq h$.
Every $i$-edge germ at $x$ spans with $e$ a unique square. The opposite
$i$-edge germ of this square at $y$ defines a bijection
\begin{equation}
 \tau_e^i:\mathsf A_i(x)\longrightarrow\mathsf A_i(y).
 \tag{7.4}
\end{equation}
The inverse is obtained from the same square viewed from $y$. More generally,
a face $f$ in a set $S$ of directions transports every missing coordinate
$i\notin S$ between its opposite vertices. The cube compatibility makes this
transport independent of the order in which the directions of $S$ are crossed.

\begin{definition}[Compatible cubical component codes]
\label{def:cubical-component-datum}
\leavevmode\newline
A \emph{compatible component-code datum} on $\widehat X$ consists of binary codes
\[
 C_{i,x}\leq\mathbb F_2^{\mathsf A_i(x)}
 \qquad(x\in\widehat X_0,\ i\in[d])
\]
and integers $k_1,\ldots,k_d$ such that
\[
 \dim C_{i,x}=k_i
\]
for all $x$, and such that, whenever $e$ is an edge of direction $h$ from $x$
to $y$ and $i\neq h$,
\begin{equation}
 P_{\tau_e^i}(C_{i,x})=C_{i,y}.
 \tag{7.5}
\end{equation}
\end{definition}

No transport condition in the direction of $e$ itself is required. In the
orthogonality argument, codes are transported only in directions transverse
to a face.

\begin{lemma}[Permutation-invariant datum]
\label{lem:cubical-permutation-datum}
Choose, independently for every $i\in[d]$, either
\[
 C_{i,x}=\operatorname{Rep}(\mathsf A_i(x))\quad\text{for all $x$},
 \qquad\text{or}\qquad
 C_{i,x}=\operatorname{Even}(\mathsf A_i(x))\quad\text{for all $x$}.
\]
Then (7.5) holds for every transition system.
\end{lemma}

\begin{proof}
Both repetition and even-weight codes are invariant under all coordinate
permutations.
\end{proof}

\subsection{Corner selectors and CSS orthogonality}

For $\epsilon\in\mathbb F_2^d$, write
\[
 \bar\epsilon=\epsilon+\mathbf1
\]
for its antipodal type, where $\mathbf1=(1,\ldots,1)$.

\begin{definition}[Admissible corner selector]
\label{def:admissible-selector}
A pair $(\mathcal T_X,\mathcal T_Z)$ of subsets of $\mathbb F_2^d$ is an
\emph{admissible corner selector} if
\begin{equation}
 \overline{\mathcal T_X}\cap\mathcal T_Z=\varnothing,\qquad
 \overline{\mathcal T_X}=\{\bar\epsilon:\epsilon\in\mathcal T_X\}.
 \tag{7.6}
\end{equation}
Thus no selected $X$-type is antipodal to a selected $Z$-type. The two selector
sets themselves are allowed to intersect.
\end{definition}

We now put one physical qubit on every element of $\Omega_d(X)$. Via the chart
$\kappa_x$, define at a selected vertex $x$ the local spaces
\begin{align}
 L_X(x)&=\bigotimes_{i=1}^d C_{i,x}\leq\mathbb F_2^{\Omega_d(x)}
      \qquad\bigl(\operatorname{type}(x)\in\mathcal T_X\bigr),\tag{7.7}\\
 L_Z(x)&=\bigotimes_{i=1}^d C_{i,x}^\perp\leq\mathbb F_2^{\Omega_d(x)}
      \qquad\bigl(\operatorname{type}(x)\in\mathcal T_Z\bigr).\tag{7.8}
\end{align}
Let $\jmath_x$ extend a vector by zero from $\Omega_d(x)$ to $\Omega_d(X)$,
and set
\begin{equation}
 S_X^{(d)}=\sum_{\operatorname{type}(x)\in\mathcal T_X}\jmath_x L_X(x),\qquad
 S_Z^{(d)}=\sum_{\operatorname{type}(z)\in\mathcal T_Z}\jmath_z L_Z(z).
 \tag{7.9}
\end{equation}

\begin{theorem}[Top-dimensional CSS orthogonality]
\label{thm:top-cube-orthogonality}
For every compatible cubical compo\-nent-code datum and every admissible
corner selector,
\[
 S_X^{(d)}\perp S_Z^{(d)}.
\]
Hence (7.9) defines a binary CSS code on the top cubes of $\widehat X$.
\end{theorem}

\begin{proof}
It is enough to pair a local $X$-check based at $x$ with a local $Z$-check
based at $z$. Put
\[
 \epsilon=\operatorname{type}(x),\quad
 \eta=\operatorname{type}(z),\quad
 S=\{i:\epsilon_i\neq\eta_i\},\quad J=[d]\setminus S.
\]
If no top cube contains both vertices, the inner product is zero. Otherwise
the common top cubes split into disjoint classes indexed by the faces $f$ in
the directions $S$ having $x$ and $z$ as opposite vertices. Fix one such face.
The top cubes containing $f$ are, in the chart at $x$, naturally parametrised by
\begin{equation}
 \prod_{j\in J}\mathsf A_j(x),
 \tag{7.10}
\end{equation}
because the coordinates in $S$ are fixed by $f$ and the remaining coordinates
vary freely.

Restriction to this box is contraction of the tensor factors in the directions
$S$. Consequently the restricted $X$-check belongs to
\[
 \bigotimes_{j\in J}C_{j,x}.
\]
Transport along $f$ identifies (7.10) with the analogous box at $z$. By
repeated use of (7.5), the restricted $Z$-check belongs, in the same
coordinates, to
\[
 \bigotimes_{j\in J}C_{j,x}^\perp.
\]
Admissibility says that $\eta\neq\bar\epsilon$, hence $J\neq\varnothing$.
For pure tensors on the box,
\[
 \left\langle\bigotimes_{j\in J}u_j,\bigotimes_{j\in J}v_j\right\rangle
 =\prod_{j\in J}\langle u_j,v_j\rangle=0
\]
when $u_j\in C_{j,x}$ and $v_j\in C_{j,x}^\perp$. By bilinearity, the two
restricted local spaces are orthogonal. Summing over the disjoint faces $f$
proves the claim.
\end{proof}

\begin{definition}
The CSS code defined in Theorem~\ref{thm:top-cube-orthogonality} is denoted
\[
 \mathcal Q_d(X;\mathbf C,\mathcal T_X,\mathcal T_Z),\qquad
 \mathbf C=(C_{i,x})_{i,x}.
\]
\end{definition}

The non-antipodality condition is sharp for this general tensor argument.
If $x$ and $z$ are antipodal corners of a top cube, then their common support
can consist of isolated top cubes; there is no free coordinate direction on
which $C_i$ can be paired with $C_i^\perp$.

\subsection{Parameters and standard selectors}

Put
\[
 s_X=|\mathcal T_X|,\qquad s_Z=|\mathcal T_Z|,\qquad r_i=\frac{k_i}{\Delta_i}.
\]

\begin{theorem}[Dimension and qLDPC bounds]
\label{thm:top-cube-dimension-ldpc}
The code $\mathcal Q_d(X;\mathbf C,\mathcal T_X,\mathcal T_Z)$ has block length \(
 n=ND\) 
and encodes at least
\begin{equation}
 K\geq ND-Ns_X\prod_{i=1}^d k_i-Ns_Z\prod_{i=1}^d(\Delta_i-k_i)
 \tag{7.11}
\end{equation}
qubits. Equivalently,
\begin{equation}
 \frac K n\geq1-s_X\prod_{i=1}^d r_i-s_Z\prod_{i=1}^d(1-r_i).
 \tag{7.12}
\end{equation}
Using pure-tensor bases, every displayed check has weight at most $D$. Every
qubit occurs in at most
\begin{equation}
 s_X\prod_{i=1}^d k_i\quad X\text{-checks},\qquad
 s_Z\prod_{i=1}^d(\Delta_i-k_i)\quad Z\text{-checks}.
 \tag{7.13}
\end{equation}
In particular, for fixed $d$ and fixed directional degrees, any growing family
is qLDPC.
\end{theorem}

\begin{proof}
There are $N$ vertices of each type. At an $X$-selected vertex the local
check space has dimension $\prod_i k_i$, while at a $Z$-selected vertex it
has dimension $\prod_i(\Delta_i-k_i)$. Thus the dimensions of the two global
check spaces are bounded above by the two subtracted terms in (7.11). The
CSS dimension formula gives the result.

A pure tensor is supported in one local box of size $D$. Every top cube has
exactly one vertex of each type; hence it meets exactly $s_X$ selected
$X$-vertices and $s_Z$ selected $Z$-vertices. Counting the basis checks at
these vertices proves (7.13).
\end{proof}

There are convenient balanced selectors with the same number of selected
$X$- and $Z$-types.

\begin{definition}[Standard selectors]
\label{def:standard-selectors}
For $\epsilon\in\mathbb F_2^d$, let $|\epsilon|$ be its Hamming weight.
\begin{enumerate}
\item[(i)] If $d=2m$ is even, set
 \[
  \mathcal T_X^{\mathrm{std}}=\{\epsilon:|\epsilon|\equiv0\pmod2\},\qquad
  \mathcal T_Z^{\mathrm{std}}=\{\epsilon:|\epsilon|\equiv1\pmod2\}.
 \]
\item[(ii)] If $d=2m+1$ is odd, set
 \begin{align*}
  \mathcal T_X^{\mathrm{std}}&=\{\epsilon:\epsilon_d=0,\
    \epsilon_1+\cdots+\epsilon_{d-1}=0\text{ in }\mathbb F_2\},\\
  \mathcal T_Z^{\mathrm{std}}&=\{\epsilon:\epsilon_d=0,\
    \epsilon_1+\cdots+\epsilon_{d-1}=1\text{ in }\mathbb F_2\}.
 \end{align*}
\end{enumerate}
\end{definition}

\begin{lemma}
\label{lem:standard-selector-sizes}
The standard selectors are admissible. Their sizes are
\[
 s_X=s_Z=
 \begin{cases}
  2^{d-1},&d\text{ even},\\
  2^{d-2},&d\text{ odd}.
 \end{cases}
\]
\end{lemma}

\begin{proof}
When $d$ is even, antipodal types have the same parity, while the two
selector sets have opposite parity. When $d$ is odd, the antipode of every
selected $X$-type has last coordinate $1$ and therefore cannot belong to
$\mathcal T_Z^{\mathrm{std}}$. The cardinalities are immediate.
\end{proof}

For a subset $R\subseteq[d]$, take repetition codes in the directions in $R$
and even-weight codes in the remaining directions:
\begin{equation}
 C_{i,x}=
 \begin{cases}
  \operatorname{Rep}(\mathsf A_i(x)),&i\in R,\\
  \operatorname{Even}(\mathsf A_i(x)),&i\notin R.
 \end{cases}
 \tag{7.14}
\end{equation}
Then Lemma~\ref{lem:cubical-permutation-datum} gives compatibility, and (7.12) becomes

\begin{equation}
% \begin{split}
  \frac K n\geq{}1-s_X\prod_{i\in R}\frac1{\Delta_i}
                       \prod_{i\notin R}\left(1-\frac1{\Delta_i}\right)
                {}-s_Z\prod_{i\in R}\left(1-\frac1{\Delta_i}\right)
                       \prod_{i\notin R}\frac1{\Delta_i}.
% \end{split}
 \tag{7.15}
\end{equation}

\begin{corollary}[Balanced equal-degree construction]
\label{cor:balanced-cubical-codes}
Assume $\Delta_i=\Delta$ for all $i$ and use the standard selectors.
\begin{enumerate}
\item[(i)] If $d=2m$ and $|R|=m$, then
 \begin{equation}
  \frac K n\geq1-\left(\frac{4(\Delta-1)}{\Delta^2}\right)^m.
  \tag{7.16}
 \end{equation}
\item[(ii)] If $d=2m+1$ and $|R|=m$ or $m+1$, then
 \begin{equation}
  \frac K n\geq1-\frac12\left(\frac{4(\Delta-1)}{\Delta^2}\right)^m.
  \tag{7.17}
 \end{equation}
\end{enumerate}
\end{corollary}
Note that for $d=2$, the expression (7.16) is $(1-2/\Delta)^2$, the square-code bound of \eqref{eq:canonical-square-rate} in the
equal-degree case.

\begin{proof}
For $|R|=r$, the local $X$-space has dimension $(\Delta-1)^{d-r}$ and the
local $Z$-space has dimension $(\Delta-1)^r$. We then substitute these dimensions
and the selector sizes from Lemma~\ref{lem:standard-selector-sizes} into (7.11). For $d=2m$ and $r=m$,
the total normalised subtraction is
\[
 \frac{2^{2m}(\Delta-1)^m}{\Delta^{2m}}
 =\left(\frac{4(\Delta-1)}{\Delta^2}\right)^m.
\]
For $d=2m+1$ and $r=m$, it is
\[
 \frac{2^{2m-1}\bigl((\Delta-1)^{m+1}+(\Delta-1)^m\bigr)}{\Delta^{2m+1}}
 =\frac12\left(\frac{4(\Delta-1)}{\Delta^2}\right)^m.
\]
The case $r=m+1$ interchanges the two local dimensions.
\end{proof}

\begin{proposition}[Recovery of the square construction]
Suppose that a two-coloured HD-digraph is obtained from a directional square
complex $X$ by taking both orientations of every edge and the factorisations
coming from its squares. For $d=2$, the full type lift $\widehat X$ is
naturally the quadripartite square lift of Construction~\ref{con:square-lift}. Under this
identification the standard selectors are
\[
 \mathcal T_X^{\mathrm{std}}=\{00,11\},\qquad
 \mathcal T_Z^{\mathrm{std}}=\{01,10\},
\]
and Theorem~\ref{thm:top-cube-orthogonality} is exactly Theorem~\ref{thm:square-css}.
\end{proposition}

\begin{proof}
The two type bits record the four possible corner positions in every
square, while the lifted oriented sides are precisely the four copies used in
Construction~\ref{con:square-lift}. The local box (7.1) is the row--column chart \eqref{eq:local-cartesian}. A
non-antipodal pair of opposite parity differs in exactly one coordinate, so
the face-box proof reduces to the line proof in Theorem~\ref{thm:square-css}.
\end{proof}

% Native LaTeX transcription of original Sections 8--10.
% Wording and numbering are retained from the supplied PDF.

\subsection{Fiberwise dimension estimates}

In this subsection the check spaces are those of~(7.9); we suppress
the superscript $(d)$. When the selected types have a common
coordinate, the local tensor factors give a direct-sum description
which sharpens the dimension estimate.

\begin{theorem}[Fiber decomposition]
\label{thm:fiber-dimension}
Suppose that, for some $h\in[d]$ and $b\in\mathbb F_2$, every type in
$\mathcal T_X\cup\mathcal T_Z$ satisfies $\epsilon_h=b$.
Let $\mathcal F$ be the set of $(d-1)$-faces in the directions
$[d]\setminus\{h\}$ whose $h$-th type bit is $b$.
For $f\in\mathcal F$, let $B_f$ be the set of top cubes having $f$
as their distinguished face. Then the sets $B_f$ partition the
qubits and have size $\Delta_h$. Compatibility determines a code
$C_f\leq\mathbb F_2^{B_f}$ of dimension $k_h$, independently of the
vertex of $f$ used for its chart.

For $W=\bigoplus_{f\in\mathcal F}C_f$, one has
\[
 S_X\subseteq W\subseteq S_Z^\perp,\qquad
 S_Z\subseteq W^\perp\subseteq S_X^\perp.
\]
In particular,
\[
 K=(\dim W-\dim S_X)+(\dim W^\perp-\dim S_Z).
\]
\end{theorem}

\begin{proof}
Relabel so that $h=d$ and $b=0$. Every top cube has a unique face
in directions $1,\ldots,d-1$ whose last type bit is zero. The product
link gives exactly $\Delta_d$ top cubes over each such face. Hence
\[
 \Omega_d=\bigsqcup_{f\in\mathcal F}B_f,\qquad |B_f|=\Delta_d.
\]
At a vertex $x\in f$, the local chart identifies $B_f$ with
$\mathsf A_d(x)$, the other coordinates being fixed by $f$.
Transporting $C_{d,x}$ through this identification gives $C_f$.
Across an edge of $f$ the change of coordinates is the transition
permutation in Definition~\ref{def:cubical-component-datum}.
Compatibility therefore leaves the transported code unchanged.
The edge graph of $f$ is connected, so $C_f$ is independent of $x$.
The same holds for the dual code.

A selected vertex lies in a cube of $B_f$ precisely when it is a
vertex of $f$. Restriction of a local tensor check to $B_f$ is
consequently zero or a contraction of all tensor factors except the
last. An $X$-check restricts to $C_f$ and a $Z$-check to $C_f^\perp$.
This proves $S_X\subseteq W$ and $S_Z\subseteq W^\perp$, and the
other inclusions follow by orthogonality. Since
$\dim W+\dim W^\perp=n$, the CSS dimension formula gives the
displayed identity for $K$.
\end{proof}

Write $t_+=\max\{t,0\}$.

\begin{corollary}[Dimension bound from the fibers]
\label{cor:fiber-rate}
Under the hypotheses of Theorem~\ref{thm:fiber-dimension}, put
$r_i=k_i/\Delta_i$. Then
\[
 \frac Kn\geq
 r_h\left(1-s_X\prod_{i\ne h}r_i\right)_+
 +(1-r_h)\left(1-s_Z\prod_{i\ne h}(1-r_i)\right)_+ .
\]
\end{corollary}

\begin{proof}
There are $F=N\prod_{i\ne h}\Delta_i$ fibers. Both the local row
count and the containment in $W$ bound the $X$-rank:
\[
 \dim S_X\leq
 \min\left\{Fk_h,\;Ns_Xk_h\prod_{i\ne h}k_i\right\}.
\]
Similarly,
\[
 \dim S_Z\leq
 \min\left\{F(\Delta_h-k_h),\;
 Ns_Z(\Delta_h-k_h)\prod_{i\ne h}(\Delta_i-k_i)\right\}.
\]
Subtract from $n=F\Delta_h$ and divide by $n$.
\end{proof}

\begin{remark}[Parity selectors in odd dimension]
For odd $d=2m+1$, the choice
\[
 \mathcal T_X=\mathcal T_Z
   =\{\epsilon\in\mathbb F_2^d:|\epsilon|\text{ is even}\}
\]
is admissible: taking the antipode changes parity. Intersecting
selectors are permitted in Definition~\ref{def:admissible-selector}.
For balanced equal-degree repetition/even-weight components, the
rate bound becomes
\[
 \frac Kn\geq
 1-\left(\frac{4(\Delta-1)}{\Delta^2}\right)^m.
\]
For $d=3$ and $\Delta=6$ this is $4/9$.
\end{remark}

\section{Quaternionic cubical qLDPC families}

We apply the preceding construction to the explicit lattices and cube
complexes of Rungtanapirom--Stix--Vdovina~\cite{RungtanapiromStixVdovina}. We recall exactly the
arithmetic information used by the code construction and refer to that paper
for its proof.

\subsection{Function-field quaternion lattices}
Let $q$ be odd and let $L=\mathbb F_{q^2}(t)$,
with conjugation $\alpha\mapsto\bar\alpha=\alpha^q$ on the constant field.
Write $[x]$ for the class of a nonzero quaternion $x$ modulo the scalar centre.
The quaternion algebra used in~\cite{RungtanapiromStixVdovina} may be written
\[
 D=(L/\mathbb F_q(t),\bar{\ },t)
   =L\{F\}/(F^2=t,\ F\alpha=\bar\alpha F).
\]
For $\tau\in\mathbb F_q^\times$, define the directional generator set
\begin{equation}
 \mathcal A_\tau
 =\{[1+\alpha F]:\alpha\in\mathbb F_{q^2},\
             N_{\mathbb F_{q^2}/\mathbb F_q}(\alpha)=\tau^{-1}\}.
 \tag{8.1}
\end{equation}
It has $q+1$ elements. If $\tau\ne\sigma$, then the unique interchange of a
$\tau$-step and a $\sigma$-step is given explicitly by
\begin{equation}
 [1+\alpha F][1+\beta F]
   =[1+\zeta_\alpha(\beta)\beta F]
      [1+\zeta_\beta(\alpha)\alpha F],
 \tag{8.2}
\end{equation}
where
\begin{equation}
 \zeta_\alpha(\beta)
   =\frac{1+\alpha/\beta}{1+\bar\alpha/\bar\beta}
   \in\ker\bigl(N_{\mathbb F_{q^2}/\mathbb F_q}\bigr).
 \tag{8.3}
\end{equation}
The denominator is nonzero because $\tau\ne\sigma$ forces
$N(\alpha)\ne N(\beta)$. The first factor on the right of~(8.2) again
belongs to $\mathcal A_\sigma$ and the second to $\mathcal A_\tau$.

Choose distinct elements
\[
 S_0=\{\tau_1,\ldots,\tau_d\}\subset\mathbb F_q^\times,
 \qquad S=\{0,\infty\}\cup S_0.
\]
Thus $d\leq q-1$. Conversely, for every prescribed fixed dimension $d$,
one may choose an odd prime power $q$ with $q-1\geq d$ and then choose
such a set $S_0$. The group
\[
 \Gamma_S=\langle\mathcal A_{\tau_1},\ldots,
                    \mathcal A_{\tau_d}\rangle
\]
acts simply transitively on the vertices of
\begin{equation}
 \mathcal T_S=T_{q+1}^d.
 \tag{8.4}
\end{equation}
Its relations are the inverse relations inside each $\mathcal A_{\tau_i}$
and the four-term relations~(8.2). In particular, these relations give an
explicit directional cube complex with one vertex. Associativity of the
group product, equivalently the cubical compatibility proved in~\cite{RungtanapiromStixVdovina}, makes
all higher cubes consistent.

For a nonzero ideal $I$ of the ring of $S$-integers, let $\Gamma_S(I)$
be the principal congruence subgroup and set
\begin{equation}
 X_S(I)=\Gamma_S(I)\backslash\mathcal T_S,
 \qquad G_I=\Gamma_S/\Gamma_S(I),\qquad N_I=|G_I|.
 \tag{8.5}
\end{equation}
The vertices of $X_S(I)$ are naturally $G_I$, and its direction-$i$ edges
are the Cayley edges defined by the image of $\mathcal A_{\tau_i}$. The
factorisation table~(8.2) attaches the squares and, by compatibility, all
cubes.

\begin{theorem}[Function-field quaternionic quantum codes]
Let $q$ be odd and let $S_0\subset\mathbb F_q^\times$ have cardinality
$d\geq2$. For every principal congruence level $I$, apply the balanced
repetition/even-weight construction of Corollary~\ref{cor:balanced-cubical-codes} to the full type lift
of $X_S(I)$. Then the resulting CSS code has length
\begin{equation}
 n_I=N_I(q+1)^d.
 \tag{8.6}
\end{equation}
Writing $d=2m$ or $d=2m+1$, its dimension satisfies respectively
\begin{align}
 \frac{K_I}{n_I}&\geq1-\left(\frac{4q}{(q+1)^2}\right)^m,
       &&d=2m,\tag{8.7}\\
 \frac{K_I}{n_I}&\geq1-\frac12\left(\frac{4q}{(q+1)^2}\right)^m,
       &&d=2m+1.\tag{8.8}
\end{align}
For fixed $q$ and $d$, prime levels of increasing norm give an explicit
positive-rate qLDPC family. The base complexes $X_S(I)$ and
their full type lifts are cubical Ramanujan complexes.
\end{theorem}

\begin{proof}
The simple transitivity and the description of the congruence quotients
are proved in~\cite[Cor.~2.25, Thm.~2.29, and Rem.~6.16]{RungtanapiromStixVdovina}. Every directional
valency is $\Delta=q+1$, so~(8.6) follows from Proposition~\ref{prop:cubical-local-boxes},
and~(8.7)--(8.8) follow from Corollary~\ref{cor:balanced-cubical-codes}. Since
\[
 \frac{4q}{(q+1)^2}<1
\]
for $q>1$, the displayed lower bounds are positive. The check and qubit
degrees are constant when $q,d$ are fixed by Theorem~\ref{thm:top-cube-dimension-ldpc}.

For a prime level $\mathfrak p$ with residue-field cardinality $Q$, strong
approximation in~\cite[Rem.~6.12]{RungtanapiromStixVdovina} gives
\[
 \operatorname{PSL}_2(\mathbb F_Q)\leq G_{\mathfrak p}
          \leq\operatorname{PGL}_2(\mathbb F_Q).
\]
Since $Q$ is odd,
\begin{equation}
 \frac{Q(Q^2-1)}2\leq N_{\mathfrak p}\leq Q(Q^2-1).
 \tag{8.9}
\end{equation}
Thus the block lengths tend to infinity along prime levels of increasing
norm. The factorisation formula~(8.2) makes the local transition tables
explicit by finite-field arithmetic.

Finally, \cite[Thm.~6.14]{RungtanapiromStixVdovina} proves that the function-field congruence quotients
in odd characteristic are cubical Ramanujan. Their type lifts remain
cubical Ramanujan by Proposition~\ref{prop:type-lift-spectra}.
\end{proof}

\begin{example}[The $T_6^3$ family]
\label{ex:t6-cubical-family}
Take $q=5$ and $S_0=\{2,3,4\}\subset\mathbb F_5^\times$. The lattice
displayed explicitly in~\cite[Ex.~2.36]{RungtanapiromStixVdovina} acts simply transitively on $T_6^3$.
For a congruence level $I$, put $N=N_I$. Use
\[
 \mathcal T_X=\{000,110\},\qquad
 \mathcal T_Z=\{100,010\},
\]
and choose a repetition code in the first direction and even-weight codes
in the other two. At each selected $X$-vertex the local check space has
dimension
\[
 1\cdot5\cdot5=25,
\]
whereas at each selected $Z$-vertex it has dimension
\[
 5\cdot1\cdot1=5.
\]
Thus
\[
 n=6^3N=216N,\qquad
 K\geq216N-2(25N)-2(5N)=156N.
\]
The shared all-ones checks give the sharper bound $K\geq156N+2$;
see Proposition~\ref{prop:example-dimensions}. Consequently
\begin{equation}
 \frac Kn\geq\frac{13}{18}+\frac1{108N}.
 \tag{8.10}
\end{equation}
A pure-tensor generating choice displays $50N$ $X$-checks and $10N$
$Z$-checks.
\end{example}

\subsection{Hurwitz quaternion lattices}
The rational construction of~\cite{RungtanapiromStixVdovina} starts with the Hamilton quaternion
algebra
\[
 D=\left(\frac{-1,-1}{\mathbb Q}\right)
\]
and its Hurwitz maximal order. For every odd prime $p$, the paper
constructs a projective generator set, which we denote by
$\mathcal A'_p$, of cardinality $p+1$. If
\[
 S_0=\{p_1,\ldots,p_d\},
\]
then the group
\[
 \Gamma'_S=\langle\mathcal A'_{p_1},\ldots,
                          \mathcal A'_{p_d}\rangle
\]
acts simply transitively on the vertices, and without fixing cells, of
\begin{equation}
 T_{p_1+1}\times\cdots\times T_{p_d+1};
 \tag{8.11}
\end{equation}
see~\cite[Thm.~3.16]{RungtanapiromStixVdovina}. Unique factorisation in the Hurwitz order gives
the directional interchange permutations and hence the complete cube
structure.

Let $H\triangleleft\Gamma'_S$ be a finite-index normal subgroup and put
\[
 X_H=H\backslash\bigl(T_{p_1+1}\times\cdots\times T_{p_d+1}\bigr),
 \qquad N_H=[\Gamma'_S:H].
\]
For standard selectors and the repetition/even-weight choice~(7.14),
Theorem~\ref{thm:top-cube-dimension-ldpc} gives
\begin{equation}
 n_H=N_H\prod_{i=1}^d(p_i+1)
 \tag{8.12}
\end{equation}
and
\begin{equation}
 \begin{split}
 \frac{K_H}{n_H}\geq{}&1-s_X\prod_{i\in R}\frac1{p_i+1}
                          \prod_{i\notin R}\frac{p_i}{p_i+1}\\
                    &{}-s_Z\prod_{i\in R}\frac{p_i}{p_i+1}
                          \prod_{i\notin R}\frac1{p_i+1}.
 \end{split}
 \tag{8.13}
\end{equation}
Any tower with $N_H\to\infty$ and a positive right-hand side therefore
gives a qLDPC family. Such towers exist. Indeed, conjugation on
the four-dimensional $\mathbb Q$-vector space $D$ embeds
$\operatorname{PGL}_1(D)$ into $\operatorname{GL}(D)$. Hence the finitely
generated group $\Gamma'_S$ is linear over $\mathbb Q$. After clearing
the finitely many denominators occurring in a generating set, every
nonidentity matrix remains nonidentity after reduction modulo some prime
outside that denominator set. Thus $\Gamma'_S$ is residually finite.
Since it is infinite and finitely generated, intersections of finitely many
such finite-index normal kernels give a nested normal tower whose indices
tend to infinity. This supplies growing finite inputs for the
Hurwitz cubical construction.

\begin{example}[The $T_4\times T_6\times T_8$ family]
\label{ex:hurwitz-3-5-7-family}
For $S_0=\{3,5,7\}$, \cite[Ex.~3.17]{RungtanapiromStixVdovina} gives an explicit torsion-free
lattice on
\[
 T_4\times T_6\times T_8.
\]
Use the same selectors as in Example~\ref{ex:t6-cubical-family}, even-weight codes in the first
two directions, and a repetition code in the third direction. The local
$X$- and $Z$-space dimensions are
\[
 3\cdot5\cdot1=15,\qquad1\cdot1\cdot7=7.
\]
For $N=[\Gamma'_{\{3,5,7\}}:H]$, the code has
\[
 n=4\cdot6\cdot8\,N=192N,\qquad
 K\geq192N-2(15N)-2(7N)=148N,
\]
from the local row count. The fiber calculation in
Proposition~\ref{prop:example-dimensions} gives $K\geq154N+2$. Thus
\begin{equation}
 \frac Kn\geq\frac{77}{96}+\frac1{96N}.
 \tag{8.14}
\end{equation}
Among the one-repetition/two-even choices, placing the repetition code
in the largest-valency direction maximises the initial local row-count
bound.
\end{example}

\begin{remark}[The doubling construction]
The higher-dimensional doubles $D(X_S)$ of~\cite[Sec.~5]{RungtanapiromStixVdovina} are again
one-vertex cube complexes covered by products of regular trees, so the
local construction of Section~7 applies to every finite cover of such a
double.
\end{remark}

\subsection{Sharper dimension estimates}

\begin{proposition}
\label{prop:example-dimensions}
At every level of Examples~\ref{ex:t6-cubical-family} and
\ref{ex:hurwitz-3-5-7-family}, the block lengths and dimensions satisfy
\[
 \begin{array}{lll}
 T_6^3:& n=216N,& K\geq156N+2,\\[2pt]
 T_4\times T_6\times T_8:& n=192N,& K\geq154N+2.
 \end{array}
\]
\end{proposition}

\begin{proof}
Both examples use
$\mathcal T_X=\{000,110\}$ and $\mathcal T_Z=\{100,010\}$.
For the $T_6^3$ family, each of the two selected $X$-type subspaces
contains the global all-ones vector: sum the local all-ones checks
at all vertices of that type. The same is true for the two
$Z$-type subspaces. Their respective local dimensions are $25$
and $5$, so
\[
 \dim S_X\leq50N-1,\qquad \dim S_Z\leq10N-1.
\]
The CSS dimension formula gives $K\geq156N+2$.

For the $T_4\times T_6\times T_8$ family, every top cube has a
unique direction-$\{1,2\}$ face whose third type bit is zero.
There are $N\Delta_1\Delta_2=24N$ such faces, and precisely eight
top cubes contain each one. This is the fiber partition of
Theorem~\ref{thm:fiber-dimension}. Since the third $X$-component
is a repetition code, every $X$-check is constant on these fibers.
Identify fiber-constant vectors with vectors on the $24N$ faces.
In these face coordinates, a local pure-tensor $X$-check is a
tensor of an $\operatorname{Even}_4$ word and an
$\operatorname{Even}_6$ word. Its total parity is zero, and hence
the entire $X$-check space lies in the even-weight subspace on the
face set. Therefore
\[
 \dim S_X\leq24N-1.
\]
The two $Z$-type subspaces have total local dimension $14N$ and
again share the global all-ones vector, since their local factors
are $\operatorname{Rep}_4$, $\operatorname{Rep}_6$, and
$\operatorname{Even}_8$. Thus
\[
 \dim S_Z\leq14N-1,
\]
which gives $K\geq154N+2$.
\end{proof}

\section{Special cases}

\subsection{Left--right Cayley complexes}
Let $G$ be a finite group, and let $A=A^{-1}$ and $B=B^{-1}$ be finite
subsets. Form a two-coloured digraph on $G$ by
\[
 g\xrightarrow{a}ag\quad(a\in A),\qquad
 g\xrightarrow{b}gb\quad(b\in B).
\]
Left and right multiplication commute, so
\begin{equation}
 g\xrightarrow{a}ag\xrightarrow{b}agb
 \quad\sim\quad
 g\xrightarrow{b}gb\xrightarrow{a}agb.
 \tag{9.1}
\end{equation}
This is a regular left/right-rigid two-dimensional digraph. Its transition
maps preserve the labels $a$ and $b$, hence it has a strict framing.

\begin{proposition}
For the digraph~(9.1), the quadripartite lift has squares
\[
 q(g,a,b)=\{g_{00},(ag)_{01},(gb)_{10},(agb)_{11}\}.
\]
For fixed short codes $C_A\leq\mathbb F_2^A$ and
$C_B\leq\mathbb F_2^B$, the code of Definition~\ref{def:square-quantum-code} is the four-type quantum
Tanner code with the left--right local check prescription
of~\cite{LeverrierZemorQTC,LeverrierZemorDecode}, on the corresponding Cayley
complex and local check spaces $C_A\otimes C_B$ and
$C_A^\perp\otimes C_B^\perp$.
\end{proposition}

\begin{proof}
The displayed square is the lift of~(9.1). Because labels are unchanged
by factorisation, all four local Cartesian charts identify a square with
the same pair $(a,b)$. The local and global check spaces therefore agree
term by term with those in the left--right Cayley construction.
\end{proof}

Under the directional spectral and local robustness hypotheses of
Section~12, this four-type construction gives linear distance and
the sequential decoder of~\cite{LeverrierZemorDecode}. Combining
these conclusions with a positive rate bound gives asymptotically
good qLDPC families. The four type copies distinguish the corners,
including for generating sets containing involutions or conjugate
elements, and diagonal edges are counted with their multiplicities.

\subsection{Pairwise and top-dimensional uses of a \texorpdfstring{$k$}{k}-dimensional digraph}

\begin{proposition}
Let $\Gamma$ be a finite $k$-dimensional digraph, and let $i\ne j$.
Its restriction to colours $i,j$ is a two-dimensional digraph. If this
restriction is regular and left/right rigid, then every compatible
component-code datum on it produces a CSS code by Definition~\ref{def:square-quantum-code}. Thus a
$k$-dimensional digraph produces a square code for every admissible pair
of colours.

If, in addition, $\Gamma$ is the HD-digraph associated in~\cite{LarsenVdovina} with a
regular cube complex $X$ covered by a product of $k$ trees, then a
compatible component-code datum in all $k$ directions and an admissible
pair of corner selectors produce the top-dimensional code
$\mathcal Q_k(X;\mathbf C,\mathcal T_X,\mathcal T_Z)$ of Section~7.
The cubic compatibility axiom makes coordinate interchange independent
of the order of adjacent swaps and hence makes every higher cube
well defined.
\end{proposition}

\begin{proof}
The factorisation axiom for a chosen pair is inherited from the
$k$-dimensional digraph, and the square-code assertion follows from the
preceding sections. For the full construction, the correspondence in~\cite{LarsenVdovina}
identifies the pairwise factorisations with the two-faces of $X$. The
three-colour axiom is the braid relation for adjacent factorisations,
which is precisely the compatibility needed to assemble these faces into
cubes and to define the face transports used in Theorem~\ref{thm:top-cube-orthogonality}.
\end{proof}

Thus the pairwise and top-dimensional constructions are complementary.
The former uses only one two-colour slice and places qubits on its
squares; the latter couples all directions and places qubits on
top-dimensional cubes.

\subsection{Labelled local views}
Mostad, Rosnes, and Lin~\cite{MostadRosnesLin} extend quantum
Tanner codes to labelled local views and general square complexes,
including asymptotically good non-Cayley Schreier families. Their
framework and spectral distance theorem are directly relevant here.
The subsequent extension in~\cite{MostadRosnesLinImproved} replaces
the local tensor code by a Tanner code on a more general bipartite graph.

The HD-digraph description used in this paper specifies the square
factorisations and their higher-dimensional compatibility.
Definition~\ref{def:compatible-code-datum} records the condition on
local codes under changes of charts. Section~4 describes it through
transverse holonomy, and Section~12 gives the spectral distance and
decoding proof with these changes of coordinates retained throughout.
The component codes may depend on the vertex. This flexibility
lets one use the natural coordinate transports of a cubical family
in both the check construction and the spectral argument.

\subsection{The spectral distance and decoding argument}
The distance proof follows the minimum-line-norm argument of
\cite[Section~3]{LeverrierZemorDecode}. The sequential decoder
and its four-field mismatch representation follow
\cite[Sections~4--5]{LeverrierZemorDecode}.
The geometric inputs are the expander mixing bounds for the
directional and opposite-corner graphs. Compatibility is used
when a row or column codeword is described at the other endpoint
of a side. The proof thus applies to compatible robust data with general
local coordinate transports.

For the arithmetic application, we verify the directional
Ramanujan estimates directly on congruence quotients. The
four-type left--right squares of Section~\ref{reglue:subsection}
combine these spectra with strict Cartesian framings. Thus the
robust component pairs give compatible local data at every
congruence level. This yields an arithmetic instance of the
Leverrier--Z\'emor construction with a finite deterministic
selection of the local codes and explicit assembly of the sparse
check matrices from the congruence data.

\subsection{Cubical constructions}
Dinur, Lin, and Vidick~\cite{DinurLinVidick} use cellular chain
complexes with local coefficient data and higher-dimensional
expansion to construct almost-good quantum locally testable
codes. Bafna--Li--Nguyen~\cite{BafnaLiNguyen} develop a cubical
construction with quaternionic complexes and structured component
codes. The constructions of Chen--Huang--Liu--Tang
\cite{ChenHuangLiuTang} and Gay--Jeronimo \cite{GayJeronimo}
also concern quantum local testability.

For the selected-corner construction of Section~7, admissible
corner selectors give commuting top-cube checks in every dimension.
The product-link geometry makes their block lengths, dimensions,
and sparse check supports explicit. The fiber decomposition gives
sharper dimension bounds, including the three-dimensional examples
of Section~8.

For the square construction, Section~12 proves linear distance,
sequential decoding from exact syndromes, and confinement throughout
a specified linear range of reduced weights. These conclusions,
together with the arithmetic construction of the local and global
data, give the quantum Tanner families of
Theorem~\ref{main:arithmetic}.

\subsection{Advantages in relation to the cited constructions}
\label{subsec:construction-advantages}

We record how the explicit arithmetic inputs, the compatibility
criterion, and the construction algorithms complement the results
cited above.

\paragraph{\emph{Arithmetic choice of quantum Tanner families.}}
The left--right construction and the distance and decoding arguments
of Leverrier--Z\'emor
\cite{LeverrierZemorQTC,LeverrierZemorDecode} provide the coding
framework. The additional arithmetic content of the present paper is
an explicit choice of the finite groups, directional generators, and
congruence levels in every positive arithmetic characteristic.
Theorem~\ref{main:arithmetic} allows both the characteristic and the
target binary rate $R\in(0,1)$ to be prescribed.
Theorem~\ref{thm:direct-quaternionic-spectra} supplies the groups
$G_P=\operatorname{PSL}_2(\mathbb F_{q^m})$ at the admissible prime
levels, together with the directional and diagonal bounds
$2\sqrt q$ and $4q$. The block length is explicitly
$n_P=(q+1)^2|G_P|$. Thus the arithmetic parameter determines the
finite geometry and its spectral estimates, while the same fixed
local data give the rate, distance, and decoding guarantees throughout
the family. This is useful when a construction is to be specified
from congruence data with a chosen characteristic and rate.

\paragraph{\emph{Compatibility and decoding in local coordinates.}}
The labelled local views of Mostad--Rosnes--Lin
\cite{MostadRosnesLin} give general square-complex constructions,
non-Cayley families, and a spectral distance theorem; their
extension~\cite{MostadRosnesLinImproved} also allows Tanner codes
on general bipartite graphs as local codes. For locally Cartesian
cubical inputs, our formulation adds an intrinsic description of the
component-code compatibility. Proposition~\ref{prop:holonomy-criterion}
parametrizes compatible assignments by invariant codes at roots of
the transverse components, and reconstructs the other local codes by
path transport. This gives a systematic way to use the coordinates
provided by a cube complex or its square-factorisation tables.
Theorem~\ref{thm:spectral-transfer} carries these transports through
the minimum-line-norm and mismatch arguments, including the
sequential decoder and the quantitative confinement estimate for
the prescribed check matrices. The benefit is a single coordinate
description for the local constraints, commutation, distance,
and decoding, with vertex-dependent compatible component data.

\paragraph{\emph{Choice of binary component codes.}}
The arithmetic cubical construction of Bafna--Li--Nguyen
\cite{BafnaLiNguyen} uses structured Reed--Solomon local codes
adapted to the projective symmetries of the quaternionic complex.
For the arithmetic square family considered here,
Proposition~\ref{reglue:framing} supplies strict Cartesian charts,
so every fixed binary component pair defines compatible data.
Lemma~\ref{reglue:local-selection} then selects independently chosen
component codes of complementary dimensions, with the required
primal and dual product expansion, by a terminating finite search.
Once this choice is made, the same pair applies at every admissible
prime level. This provides local-code freedom within the quaternionic
construction: the arithmetic characteristic and the congruence level
govern the geometry, and the prescribed-rate quantum codes retain
the binary alphabet. For the qLDPC distance and decoding problem,
the resulting realization uses two arithmetic directions and a fixed
pair of binary component codes.

\paragraph{\emph{Direct control of cubical check placement.}}
The chain and sheaf constructions of
\cite{DinurLinVidick,BafnaLiNguyen,ChenHuangLiuTang,GayJeronimo}
develop higher-dimensional expansion for quantum local testability.
The selected-corner construction of Section~7 provides a complementary
direct description of tensor checks on the top cubes. Admissible
corner selectors determine which vertex types support each Pauli
check, and Theorem~\ref{thm:top-cube-orthogonality} proves commutation
from the common-face geometry and local tensor duality.
Theorem~\ref{thm:top-cube-dimension-ldpc} expresses the dimension and
sparsity bounds in terms of the directional degrees, component
dimensions, and selector sizes. The fiber decomposition of
Theorem~\ref{thm:fiber-dimension} further sharpens the rank estimates.
Together with the global dependencies among local checks, this
gives the explicit three-dimensional bounds of
Proposition~\ref{prop:example-dimensions}. These formulas make the
effect of the component and selector choices explicit in every
dimension and give direct control of the prescribed check supports.

\paragraph{\emph{Construction from the congruence parameter.}}
The arithmetic realization also comes with a complete bound for
producing the code data. After the finite local preprocessing of
Lemma~\ref{reglue:local-selection},
Theorem~\ref{thm:complexity-arithmetic} constructs the prescribed
sparse check matrices from either an admissible prime polynomial
$P$ or its sufficiently large even degree $m$ in
$O(n_P\operatorname{polylog}n_P)$ bit operations. The square labels
$(g,a,b)$ give the incidence and coordinate tables used by the
exact-syndrome sequential decoder. This makes the passage from the
arithmetic existence theorem to the full matrix output effective,
with one fixed choice of local codes and decoding tables throughout
the congruence family.

\section{Coordinate spectra and the diagonal Tanner graphs}

Fix a higher-dimensional digraph in two colors with edge sets \(E_A, E_B\).
 Let $M_A,M_B$ be the colour adjacency matrices of the base digraph,
counted with multiplicity:
\[
 \begin{aligned}
 M_A(v,u)&=|\{a\in E_A:o(a)=v,\ t(a)=u\}|,\\
 M_B(v,u)&=|\{b\in E_B:o(b)=v,\ t(b)=u\}|.
 \end{aligned}
\]

\begin{proposition}[Commuting colour matrices]
The factorisation rule gives
\begin{equation}
 M_AM_B=M_BM_A.
 \tag{10.1}
\end{equation}
The biadjacency matrix of $G_0$, with rows indexed by $V_{00}$ and
columns by $V_{11}$, is
\begin{equation}
 P_0=M_AM_B.
 \tag{10.2}
\end{equation}
If the digraph is right rigid, the biadjacency matrix of $G_1$, with rows
indexed by $V_{01}$ and columns by $V_{10}$, is
\begin{equation}
 P_1=M_A^{\mathsf T}M_B.
 \tag{10.3}
\end{equation}
\end{proposition}

\begin{proof}
The $(v,z)$ entry of $M_AM_B$ counts $A$-then-$B$ paths from $v$ to $z$.
Factorisation is a bijection from these paths to the $B$-then-$A$ paths
counted by the same entry of $M_BM_A$, proving~(10.1). A square joins
$v_{00}$ to $z_{11}$ exactly when its $A$-then-$B$ path has endpoints
$v,z$, proving~(10.2).

A square joins $u_{01}$ to $w_{10}$ exactly when its bottom-left corner
$v$ carries an $A$-edge $v\to u$ and a $B$-edge $v\to w$. Right rigidity
gives one square for every such pair. Summing over $v$ gives
\[
 P_1(u,w)=\sum_v M_A(v,u)M_B(v,w)
                =(M_A^{\mathsf T}M_B)(u,w).
\]
\end{proof}

In the cube-complex examples of~\cite{LarsenVdovina}, the coordinate matrices are
symmetric. In that case $P_0=P_1=M_AM_B$.

\begin{corollary}[Product spectral bound]
Assume $M_A,M_B$ are real symmetric, commute, and are adjacency matrices
of connected non-bipartite regular graphs of degrees $\Delta_A,\Delta_B$.
Let $\lambda_A$ and $\lambda_B$ bound the absolute values of their
nontrivial eigenvalues. Then every nontrivial singular value of the
diagonal biadjacency matrix $P=M_AM_B$ is at most
\begin{equation}
 \lambda_A\lambda_B.
 \tag{10.4}
\end{equation}
Equivalently, the nontrivial eigenvalues of the bipartite adjacency matrix
\[
 \begin{pmatrix}0&P\\P^{\mathsf T}&0\end{pmatrix}
\]
have absolute value at most $\lambda_A\lambda_B$. If both coordinate
graphs are Ramanujan, this is at most
\[
 4\sqrt{(\Delta_A-1)(\Delta_B-1)}.
\]
\end{corollary}

\begin{proof}
Commuting real symmetric matrices are simultaneously orthogonally
diagonalizable. On the all-ones vector their eigenvalues are
$\Delta_A,\Delta_B$. On every orthogonal common eigenvector the
eigenvalues $\alpha,\beta$ satisfy $|\alpha|\leq\lambda_A$ and
$|\beta|\leq\lambda_B$, while $P$ has eigenvalue $\alpha\beta$. The
bipartite adjacency eigenvalues are the positive and negative singular
values of $P$.
\end{proof}

This two-direction product estimate explains why Ramanujan HD-digraphs
are natural inputs. The same mechanism extends to all directions.

\subsection{Products of more than two directions}
Let $X$ be a directional product cube complex and let $M_i$ be its
direction-$i$ adjacency matrix on the base vertex set, with
multiplicities. The same square-completion argument works in every pair
of directions.

\begin{proposition}[Higher-dimensional diagonal operators]
The matrices $M_1,\allowbreak\ldots,\allowbreak M_d$ commute pairwise. For $J\subseteq[d]$, put
\[
 M_J=\prod_{i\in J}M_i;
\]
the product is independent of the chosen order. The $(v,w)$ entry of
$M_J$ is the number of $|J|$-cubes having $v$ and $w$ as the two corners
whose types differ exactly in the directions $J$, counted with the
natural corner multiplicity. Equivalently, in the full type lift, $M_J$
is the biadjacency matrix of the diagonal multigraph joining a fixed
type $\epsilon$ to $\epsilon+\sum_{i\in J}e_i$, with one edge for every
$J$-cube. In particular, the antipodal top-cube diagonal has biadjacency
matrix
\begin{equation}
 M_{[d]}=M_1M_2\cdots M_d.
 \tag{10.5}
\end{equation}
\end{proposition}

\begin{proof}
For $i\ne j$, a length-two path in directions $i,j$ is carried by the
unique square to a path with the directions interchanged and the same
endpoints. Therefore $M_iM_j=M_jM_i$. A product $\prod_{i\in J}M_i$
counts paths taking one step in every direction of $J$. The local
product condition completes each such path uniquely to a $J$-cube, and
adjacent interchanges do not change its terminal vertex. This proves
both the counting assertion and the diagonal interpretation.
\end{proof}

\begin{corollary}[Higher-dimensional product bound]
Assume that the $M_i$ are real symmetric adjacency matrices of connected
non-bipartite $\Delta_i$-regular graphs. If $\lambda_i$ bounds the
absolute values of the nontrivial eigenvalues of $M_i$, then every
nontrivial eigenvalue of $M_{[d]}$ has absolute value at most
\begin{equation}
 \prod_{i=1}^d\lambda_i.
 \tag{10.6}
\end{equation}
If all directional graphs are Ramanujan, this is at most
\begin{equation}
 2^d\prod_{i=1}^d\sqrt{\Delta_i-1}.
 \tag{10.7}
\end{equation}
\end{corollary}

\begin{proof}
Pairwise commuting real symmetric matrices have a common orthonormal
eigenbasis. Connectedness and non-bipartiteness make the all-ones line
the entire trivial eigenspace of each $M_i$. Hence, on any common
eigenvector orthogonal to that line, all directional eigenvalues satisfy
the corresponding nontrivial bounds. Their product is the eigenvalue of
$M_{[d]}$.
\end{proof}

For a general cubical Ramanujan quotient, a directional operator can
have a larger trivial eigenspace, including alternating type functions.
On a simultaneous eigenvector, the eigenvalue of~(10.5) is still
$\prod_i\mu_i$, where every $\mu_i$ is either a trivial value
$\pm\Delta_i$ or satisfies $|\mu_i|\leq2\sqrt{\Delta_i-1}$.
Thus~(10.7) applies to the fully nontrivial joint spectrum. Modes that
are trivial in some directions are therefore treated separately.

The resulting diagonal estimates are the spectral inputs to the
distance and decoding theorem of Section~12. At the arithmetic
prime levels selected there, each entire directional graph is
connected and nonbipartite, so the bounds hold on the full
zero-sum subspace of every fixed type class.

\section{Distance and asymptotic goodness}
\label{sec:distance-goodness}

The preceding sections establish commutation, rate bounds, and the qLDPC
property.  To obtain asymptotic goodness, we must also bound the weight of a
nontrivial logical operator.  We formulate the required condition in a way
that applies to both constructions.

Let $S_X,S_Z$ denote either the square check spaces of~\eqref{eq:square-check-spaces} or the
top-dimensional check spaces of~(7.9); in the latter case we suppress the
superscript~$(d)$.  Orthogonality gives
\[
 S_X\subseteq S_Z^\perp,\qquad S_Z\subseteq S_X^\perp.
\]
By Proposition~\ref{prop:css-parameters}, the two CSS distances are
\begin{align}
 d_X&=\min\{\operatorname{wt}(x):x\in S_Z^\perp\setminus S_X\},
       \tag{11.1}\label{eq:section11-distance-x}\\
 d_Z&=\min\{\operatorname{wt}(z):z\in S_X^\perp\setminus S_Z\}.
       \tag{11.2}\label{eq:section11-distance-z}
\end{align}
As before, an empty minimum is interpreted as~$\infty$, and the quantum
distance is $d=\min(d_X,d_Z)$.  Thus an $X$-type vector in $S_Z^\perp$
commutes with every $Z$-check; it represents a nontrivial logical operator
precisely when it does not belong to~$S_X$.  The $Z$-case is symmetric.

The rate bounds control $\dim S_X+\dim S_Z$.  A distance bound requires
information about the supports of vectors in the two set differences
above.  In the left--right Cayley construction of~\cite{LeverrierZemorQTC}, this information
comes from expansion, robust short tensor codes, and local stabiliser
reductions.  These reductions express every sufficiently small vector in
$S_Z^\perp$ as a sum of $X$-checks, and similarly after interchanging
$X$ and~$Z$.  This motivates the following condition.

\begin{definition}[Small-set reduction]
\label{def:section11-small-set}
A family of the present CSS codes has \emph{$\eta$-small-set reduction}
if $\eta>0$ is independent of the member and, for every member of block
length~$n$,
\[
 \begin{aligned}
  x\in S_Z^\perp,\quad \operatorname{wt}(x)<\eta n
       &\quad\Longrightarrow\quad x\in S_X,\\
  z\in S_X^\perp,\quad \operatorname{wt}(z)<\eta n
       &\quad\Longrightarrow\quad z\in S_Z.
 \end{aligned}
\]
\end{definition}

This condition identifies the sufficiently small vectors in each
check kernel with sums of checks of the opposite Pauli type.
Section~12 constructs these reductions by local moves under spectral
and component-code hypotheses.

\begin{proposition}
\label{prop:section11-goodness}
A family with $\eta$-small-set reduction has quantum distance at least
$\eta n$.  If, in addition, its block lengths tend to infinity and its
rate has a positive uniform lower bound, then the family is
asymptotically good.
\end{proposition}

\begin{proof}
The first implication in Definition~\ref{def:section11-small-set} excludes every vector of
weight less than $\eta n$ from $S_Z^\perp\setminus S_X$, so
$d_X\geq\eta n$.  The second gives $d_Z\geq\eta n$.  Hence
$d\geq\eta n$.  Together with a uniform bound $K/n\geq R>0$, this
is precisely asymptotic goodness.
\end{proof}

For strict left--right Cayley framings and suitable robust local
codes, the distance theorems of~\cite{LeverrierZemorQTC,LeverrierZemorDecode}
establish this condition. Section~12 proves it from directional
spectral expansion for compatible square data, together with the
local progress estimate needed for sequential decoding. Its
quaternionic application supplies the geometric and component-code
hypotheses at explicit congruence levels.

\section{Spectral distance and decoding}
\label{sec:spectral-transfer}

We extend the minimum-line-norm and mismatch arguments
of~\cite[Sections~3--5]{LeverrierZemorDecode} to compatible square
data. The proof uses directional spectral estimates and local Cartesian
charts, with component codes transported by the coordinate transitions.
This formulation applies uniformly to square complexes carrying
compatible local data.

\subsection{Spectral square data and component codes}

Let $Q$ be the square set of a quadripartite square complex with type
classes $V_{ij}$, $i,j\in\{0,1\}$, of common cardinality $M$. Every
square has one corner of each type. An $A$-side joins $V_{i0}$ to
$V_{i1}$, and a $B$-side joins $V_{0j}$ to $V_{1j}$. Assume that every
vertex has $\Delta$ sides in each direction, its incident squares form
the Cartesian product of these two sets of sides, and every mixed
two-step path completes uniquely to a square. In particular,
\[
 n=|Q|=M\Delta^2,
\]
and the stars $Q(v)$ at vertices of any one type partition $Q$.

For every pair of adjacent type classes, let $D$ be its $\Delta$-regular
biadjacency matrix. We impose the spectral hypothesis
\begin{equation}
 \|D|_{\mathbf 1^\perp}\|\leq2\sqrt\Delta.
 \label{eq:spectral-directional-bound}
\end{equation}
Here the domain and codomain have their counting-measure inner
products, and $\mathbf 1^\perp$ denotes the full zero-sum subspace
of the relevant type class. Thus the hypothesis is imposed on the
entire zero-sum domain of each adjacent-type biadjacency matrix.

Unique square completion identifies the biadjacency matrix between
opposite corners, counting squares with multiplicity, with the product
of the two intervening directional matrices. Each directional matrix
preserves the constant and zero-sum subspaces. Consequently every
diagonal biadjacency matrix $D_{\rm diag}$ satisfies
\begin{equation}
 \|D_{\rm diag}|_{\mathbf 1^\perp}\|\leq4\Delta.
 \label{eq:spectral-diagonal-bound}
\end{equation}
The corresponding mixing estimates, for subsets of the indicated
type classes, are
\begin{align}
 e(U,W)&\leq\frac{\Delta|U||W|}{M}
             +2\sqrt\Delta\sqrt{|U||W|},
             &&\text{adjacent types},
             \label{eq:spectral-edge-mixing}\\
 e_{\rm diag}(U,W)&\leq\frac{\Delta^2|U||W|}{M}
             +4\Delta\sqrt{|U||W|},
             &&\text{opposite types}.
             \label{eq:spectral-square-mixing}
\end{align}
They follow by separating each indicator function into its constant
and zero-sum parts and applying Cauchy--Schwarz. Edges and squares are
counted with multiplicity throughout.

Let $(C_{A,v},C_{B,v})$ be a compatible component datum, in the sense
of Definition~\ref{def:compatible-code-datum}, in these Cartesian
charts. We suppress $v$ when working in one chart. Write $\ell(c)$
for the number of nonzero columns of
$c\in C_A\otimes\mathbb F_2^\Delta$, and $\ell(r)$ for the number
of nonzero rows of $r\in\mathbb F_2^\Delta\otimes C_B$.

\begin{definition}[Two-sided robustness]
\label{def:spectral-robustness}
The datum is uniformly two-sided $(\delta,\kappa)$-robust if
$0<\delta,\kappa\leq1$, all four component codes
$C_{A,v},C_{B,v},C_{A,v}^\perp,C_{B,v}^\perp$ have minimum distance
at least $\delta\Delta$, and every vector $u$ in the sum of the
column and row spaces admits a decomposition $u=c+r$ such that
\begin{equation}
 \operatorname{wt}(u)\geq
       \kappa\Delta\bigl(\ell(c)+\ell(r)\bigr).
 \label{eq:spectral-product-expansion}
\end{equation}
The same condition is required after replacing both component codes
by their duals, with the same constants at every vertex.
\end{definition}

A minimum-line decomposition also satisfies
\eqref{eq:spectral-product-expansion}. For fixed component rates in
$(0,1)$, \cite[Theorem~1 and the proof of Corollary~1]{KalachevPanteleevRobust}
gives pairs with uniform product-expansion on both sides of duality
at all sufficiently large lengths. Applying product-expansion to a
nonzero vector supported on one component-code line also gives
linear distance for that component code. Thus suitable fixed
$\delta,\kappa>0$ exist. A strict framing makes every fixed pair
compatible and therefore allows these component codes to be used
throughout the complex.

Use the square check spaces
\[
 S_X=\sum_{v\in V_{00}\sqcup V_{11}}
           \iota_v(C_{A,v}\otimes C_{B,v}),\qquad
 S_Z=\sum_{v\in V_{01}\sqcup V_{10}}
           \iota_v(C_{A,v}^\perp\otimes C_{B,v}^\perp),
\]
where $\iota_v$ extends by zero. Compatibility gives $S_X\perp S_Z$
as in Section~5. For an error $e$, set
\[
 \operatorname{wt}_{S_X}(e)=\min_{s\in S_X}\operatorname{wt}(e+s).
\]
The prescribed check matrices retain a basis of each full local
check space; rows from different vertices may be globally dependent.

\begin{theorem}[Spectral distance, decoding, and confinement]
\label{thm:spectral-transfer}
Assume the square and spectral hypotheses above and a compatible,
uniformly two-sided $(\delta,\kappa)$-robust component datum. Put
\begin{equation}
 \alpha=\frac{\delta^2}{4096},\qquad
 A=\frac{1024}{\kappa^2\alpha^2},\qquad
 \Delta^2\geq4A,\qquad
 \Delta>\frac{32A}{3\alpha}.
 \label{eq:spectral-degree-conditions}
\end{equation}
Then the square CSS code has
\begin{equation}
 d_X,d_Z\geq\eta n,\qquad
 \eta=\frac{\delta^2\kappa^2}{1024\Delta}.
 \label{eq:spectral-distance-bound}
\end{equation}
From exact local syndromes, a sequential decoder corrects each
Pauli component of reduced weight less than $\gamma n$, where
\begin{equation}
 \gamma=\frac{\delta^2\kappa^2}{2^{18}\Delta}.
 \label{eq:spectral-decoding-radius}
\end{equation}
For fixed local data its running time is $O(n)$ indexed word operations.
For the prescribed local check matrices,
\begin{equation}
 \operatorname{wt}(H_Ze^T)\geq
       \chi\operatorname{wt}_{S_X}(e),\qquad
 \chi=\frac{\kappa}{\Delta^2(\kappa+2)},
 \label{eq:spectral-confinement-bound}
\end{equation}
whenever $\operatorname{wt}_{S_X}(e)<\gamma n$. The dual statements
hold with $X$ and $Z$ interchanged.
\end{theorem}

The degree conditions are independent of $M$. The theorem therefore
applies with a sufficiently large fixed degree as the number of
vertices tends to infinity. The component codes and all local
search tables are fixed before this limit is taken.

\subsection{Minimum line norm and distance}

For $y\in S_Z^\perp$, the local view at every odd-type vertex lies in
\[
 \Sigma_v=C_{A,v}\otimes\mathbb F_2^\Delta
                +\mathbb F_2^\Delta\otimes C_{B,v}.
\]
Choose column--row decompositions at these vertices. Compatibility
identifies a column codeword at the two endpoints of its $B$-side,
and a row codeword at the two endpoints of its $A$-side. Group the
columns joining $V_{0j}$ to $V_{1j}$ into $C_j$, and the rows joining
$V_{i0}$ to $V_{i1}$ into $R_i$. Since each odd type partitions $Q$,
\begin{equation}
 y=C_1+R_0=C_0+R_1.
 \label{eq:spectral-line-representation}
\end{equation}
The auxiliary vector
\begin{equation}
 y'=C_0+R_0=C_1+R_1
 \label{eq:spectral-auxiliary-vector}
\end{equation}
has the indicated local views at the even types. Let
$\|C_j\|$ and $\|R_i\|$ count nonzero component-code lines, each
side once, and define
\[
 \nu(y)=\min\bigl(\|C_0\|+\|C_1\|+\|R_0\|+\|R_1\|\bigr)
\]
over representations~\eqref{eq:spectral-line-representation}.

\begin{lemma}[Local minimality]
\label{lem:spectral-local-minimality}
Choose $y\in S_Z^\perp$ to minimise $\nu$ in its coset $y+S_X$,
and choose a representation attaining $\nu(y)$. The induced
column--row decompositions are line-minimal at all four types.
In particular, a zero local field has no incident nonzero lines.
\end{lemma}

\begin{proof}
The decompositions at the odd types are line-minimal by definition.
At an even vertex, a shorter decomposition $c'+r'=c+r$ would satisfy
\[
 t=c+c'=r+r'\in
 (C_A\otimes\mathbb F_2^\Delta)
 \cap(\mathbb F_2^\Delta\otimes C_B)=C_A\otimes C_B.
\]
Replacing the incident column and row fields changes both
expressions in~\eqref{eq:spectral-line-representation} by the local
$X$-check $\iota_v t$ and decreases the total line count. This
contradicts coset minimality. A zero field has the zero decomposition,
which uses no lines.
\end{proof}

For a representation attaining $\nu(y)$ and with local minimality
at all four types, put
\[
 S_{ij}=\{v\in V_{ij}:(C_j+R_i)|_{Q(v)}\ne0\},\qquad
 S_0=S_{00}\sqcup S_{11},\quad S_1=S_{01}\sqcup S_{10}.
\]
Every active vertex uses at least one line, so $|S_{ij}|\leq\nu(y)$.
For the distance argument set
\begin{equation}
 \alpha_d=\frac{\delta^2}{256},\qquad
 a_d=\frac{\kappa\alpha_d}{2},\qquad
 A_d=\frac{64}{\kappa^2\alpha_d^2},\qquad
 B_d=\frac{64}{\delta^2}.
 \label{eq:spectral-distance-parameters}
\end{equation}
Call a vertex exceptional if its decomposition uses at least
$\alpha_d\Delta$ lines, and ordinary otherwise; write
$S_{ij}^{\mathrm e}$ for the exceptional set.

\begin{lemma}[Spectral line estimates]
\label{lem:spectral-line-estimates}
Suppose that the representation attains $\nu(y)$, is locally
line-minimal at all four types, and satisfies $\nu(y)<a_dM$. Then
\begin{equation}
 |S_{ij}^{\mathrm e}|
       \leq\frac{A_d}{\Delta^2}|S_{\bar i\bar j}|,
 \qquad \bar i=1-i,\quad\bar j=1-j.
 \label{eq:spectral-distance-rarity}
\end{equation}
If every $t\in T\subseteq V_{00}$ shares a nonzero $C_0$-column
with an ordinary vertex of $S_{10}$, then $T\subseteq S_{00}$ and
\begin{equation}
 |T|\leq\frac{B_d}{\Delta}|S_{01}|.
 \label{eq:spectral-distance-clustering}
\end{equation}
The corresponding statements hold for rows and after relabelling
the corner types.
\end{lemma}

\begin{proof}
At an exceptional vertex, local minimality and
\eqref{eq:spectral-product-expansion} give weight at least
$\kappa\alpha_d\Delta^2$. Its nonzero squares have active opposite
corners, using $y$ or $y'$ as appropriate. With
$E=S_{ij}^{\mathrm e}$ and $W=S_{\bar i\bar j}$,
\eqref{eq:spectral-square-mixing} therefore gives
\[
 \kappa\alpha_d\Delta^2|E|
 \leq\frac{\Delta^2|E||W|}{M}
          +4\Delta\sqrt{|E||W|}.
\]
Since $|W|<a_dM=\kappa\alpha_dM/2$, this implies
\[
 \frac{\kappa\alpha_d}{2}\Delta^2|E|
       \leq4\Delta\sqrt{|E||W|},
\]
and squaring proves~\eqref{eq:spectral-distance-rarity}.

For each $t\in T$, choose a shared nonzero column whose other endpoint
$w\in S_{10}$ is ordinary. Local minimality at $t$ gives
$T\subseteq S_{00}$. The column has at least $\delta\Delta$ nonzero
entries. Fewer than $\alpha_d\Delta$ transverse rows meet it at $w$,
so at least $(\delta-\alpha_d)\Delta\geq\delta\Delta/2$ entries
survive in the local field at $w$. They give distinct $A$-sides from
$t$ to $S_{01}$. Consequently
\[
 \frac{\delta\Delta}{2}|T|
 \leq e(T,S_{01})
 \leq\frac{\Delta|T||S_{01}|}{M}
           +2\sqrt\Delta\sqrt{|T||S_{01}|}.
\]
Here $|S_{01}|<a_dM\leq\delta M/4$, and hence
\[
 \frac{\delta\Delta}{4}|T|
      \leq2\sqrt\Delta\sqrt{|T||S_{01}|}.
\]
Squaring gives~\eqref{eq:spectral-distance-clustering}.
\end{proof}

\begin{lemma}[Exactness below the line threshold]
\label{lem:spectral-line-exactness}
Under the hypotheses of Theorem~\ref{thm:spectral-transfer}, if
$y\in S_Z^\perp$ admits a representation
\eqref{eq:spectral-line-representation} with fewer than $a_dM$
nonzero lines in total, then $y\in S_X$. The dual statement holds
after interchanging the diagonal classes and the component pairs.
\end{lemma}

\begin{proof}
Minimise line norm in $y+S_X$ and choose a minimum representation;
the resulting norm remains below $a_dM$. Suppose that the resulting
vector is nonzero. Lemma~\ref{lem:spectral-local-minimality} gives
local minimality at all four types, so Lemma~\ref{lem:spectral-line-estimates}
applies. Both $S_0$ and $S_1$ are nonempty: if either were empty,
local minimality would force all four line fields to vanish.

The following argument uses only local minimality and the estimates
in Lemma~\ref{lem:spectral-line-estimates}, which are invariant under
corner and direction relabelling. Arrange
\[
 |S_1|\geq|S_0|,\qquad |S_{10}|\geq|S_{01}|.
\]
This requires no new coset minimisation. The degree conditions
\eqref{eq:spectral-degree-conditions} imply
\begin{equation}
 \Delta^2\geq4A_d,\qquad
 \Delta>\frac{32A_d}{3\alpha_d}.
 \label{eq:spectral-distance-degree}
\end{equation}
Thus at most $|S_{10}|/4$ vertices of $S_{10}$ are exceptional.
Select one nonzero line at each ordinary vertex, and retain a
direction selected at least half the time, say columns. There are
$m\geq3|S_{10}|/8$ distinct selected columns. Their other endpoints
form a set $T\subseteq S_{00}$. Each vertex supports at most
$\Delta$ columns, so
\begin{equation}
 |T|\geq\frac{m}{\Delta}
       \geq\frac{3}{16\Delta}|S_0|.
 \label{eq:spectral-distance-T-lower}
\end{equation}
Lemma~\ref{lem:spectral-line-estimates} also gives
$|T|\leq B_d|S_{01}|/\Delta\leq B_d|S_{10}|/\Delta$. Therefore
\[
 \frac{m}{|T|}\geq\frac{3\Delta}{8B_d}
                  =\frac32\alpha_d\Delta.
\]
If $\theta$ is the exceptional proportion of $T$, ordinary vertices
support fewer than $\alpha_d\Delta$ lines and any vertex supports
at most $\Delta$ selected columns. Hence
$m/|T|\leq\alpha_d\Delta+\theta\Delta$, giving
$\theta\geq\alpha_d/2$. Together with
\eqref{eq:spectral-distance-T-lower}, this yields
\[
 |S_{00}^{\mathrm e}|\geq
          \frac{3\alpha_d}{32\Delta}|S_0|.
\]
But~\eqref{eq:spectral-distance-rarity} gives
$|S_{00}^{\mathrm e}|\leq A_d|S_0|/\Delta^2$, contrary to
\eqref{eq:spectral-distance-degree}. The row case is identical after
reflection. The minimum representative is therefore zero, proving
$y\in S_X$. The dual argument is the same.
\end{proof}

If $x\in S_Z^\perp$, product-expansion at each odd type gives
\[
 \nu(x)\leq\frac{2\operatorname{wt}(x)}{\kappa\Delta}.
\]
Since $n=M\Delta^2$, the bound
\[
 \operatorname{wt}(x)<
    \frac{\kappa a_d}{2\Delta}n
    =\frac{\delta^2\kappa^2}{1024\Delta}n
\]
implies $\nu(x)<a_dM$. Lemma~\ref{lem:spectral-line-exactness}
therefore proves the distance assertion
\eqref{eq:spectral-distance-bound}, including its dual form.

\subsection{A local reduction for a small mismatch}

A representable mismatch is a vector
\[
 \zeta=C_0+C_1+R_0+R_1
\]
whose fields are sums of compatible component-code lines. Define
\[
 \mu(\zeta)=\min\bigl(\|C_0\|+\|C_1\|+\|R_0\|+\|R_1\|\bigr)
\]
over these representations. Retain $\alpha,A$ from
\eqref{eq:spectral-degree-conditions} and put
\begin{equation}
 a=\frac{\kappa\alpha}{8},\qquad B=\frac{1024}{\delta^2}.
 \label{eq:spectral-mismatch-parameters}
\end{equation}

\begin{lemma}[Spectral mismatch reduction]
\label{lem:spectral-mismatch-reduction}
Under the hypotheses of Theorem~\ref{thm:spectral-transfer}, if
$\zeta\ne0$ and $\mu(\zeta)<aM$, there exist a vertex $v$ and
$u\in\Sigma_v$, extended by zero outside $Q(v)$, such that
\begin{equation}
 \operatorname{wt}(\zeta)-\operatorname{wt}(\zeta+u)
                >\tfrac12\operatorname{wt}(u).
 \label{eq:spectral-mismatch-progress}
\end{equation}
\end{lemma}

\begin{proof}
Take a representation attaining $\mu(\zeta)$ and put
$u_v=(C_j+R_i)|_{Q(v)}$ for $v\in V_{ij}$. Each decomposition is
line-minimal: a shorter decomposition changes both parts by the
same tensor-codeword, preserving $\zeta$ and reducing the total
line count. Thus a zero local field has no incident nonzero lines.
For $S_{ij}=\{v\in V_{ij}:u_v\ne0\}$ we have
$|S_{ij}|\leq\mu(\zeta)<aM$.

Suppose that no reduction~\eqref{eq:spectral-mismatch-progress}
exists. Write
\[
 o_v=(C_{\bar j}+R_{\bar i})|_{Q(v)},\qquad
 \zeta|_{Q(v)}=u_v+o_v.
\]
Extending $u_v$ by zero, the stalled inequality is
\[
 \begin{aligned}
 \operatorname{wt}(\zeta)-\operatorname{wt}(\zeta+u_v)
 &=\operatorname{wt}(u_v+o_v)-\operatorname{wt}(o_v)\\
 &=\operatorname{wt}(u_v)
       -2|\operatorname{supp}(u_v)\cap\operatorname{supp}(o_v)|\\
 &\leq\tfrac12\operatorname{wt}(u_v).
 \end{aligned}
\]
Hence the intersection has at least $\operatorname{wt}(u_v)/4$
elements. Call a vertex exceptional if it uses at least
$\alpha\Delta$ lines. At such a vertex product-expansion gives
$\operatorname{wt}(u_v)\geq\kappa\alpha\Delta^2$. The marked
intersection squares have active opposite corners. With
$E=S_{ij}^{\mathrm e}$ and $W=S_{\bar i\bar j}$, mixing gives
\[
 \frac{\kappa\alpha}{4}\Delta^2|E|
 \leq\frac{\Delta^2|E||W|}{M}
           +4\Delta\sqrt{|E||W|}.
\]
Since $|W|<aM=\kappa\alpha M/8$, we obtain
\begin{equation}
 |S_{ij}^{\mathrm e}|
       \leq\frac{A}{\Delta^2}|S_{\bar i\bar j}|.
 \label{eq:spectral-mismatch-rarity}
\end{equation}

Let $T\subseteq V_{00}$ consist of endpoints of selected nonzero
$C_0$-columns with ordinary other endpoints in $S_{10}$. Local
minimality gives $T\subseteq S_{00}$. For each $t\in T$, choose
one such column $c$, with other endpoint $w\in S_{10}$. The stalled
inequality for $c\in\Sigma_w$, extended by zero, reads
\[
 \operatorname{wt}(\zeta)-\operatorname{wt}(\zeta+c)
 =\operatorname{wt}(c)
   -2|\operatorname{supp}(c)\setminus\operatorname{supp}(\zeta)|
 \leq\tfrac12\operatorname{wt}(c).
\]
Thus at least $\operatorname{wt}(c)/4\geq\delta\Delta/4$
entries of $c$ lie outside the support of $\zeta$. On this column,
$\zeta=c+R_1+(C_1+R_0)$, while fewer than $\alpha\Delta$ rows
of $R_1$ meet it at $w$. At least
$(\delta/4-\alpha)\Delta\geq\delta\Delta/8$ squares therefore
have nonzero $C_1+R_0$-field. They give distinct $A$-sides from $t$
to $S_{01}$. Since $|S_{01}|<aM\leq\delta M/16$,
\eqref{eq:spectral-edge-mixing} yields
\[
 \frac{\delta\Delta}{8}|T|
 \leq\frac{\Delta|T||S_{01}|}{M}
           +2\sqrt\Delta\sqrt{|T||S_{01}|},
 \qquad
 \frac{\delta\Delta}{16}|T|
       \leq2\sqrt\Delta\sqrt{|T||S_{01}|}.
\]
Consequently
\begin{equation}
 |T|\leq\frac{B}{\Delta}|S_{01}|.
 \label{eq:spectral-mismatch-clustering}
\end{equation}
The same argument applies to rows and to every relabelling of the
corner types.

Both $S_0=S_{00}\sqcup S_{11}$ and $S_1=S_{01}\sqcup S_{10}$
are nonempty, since otherwise local minimality makes all fields
zero. Relabel so that $|S_1|\geq|S_0|$ and
$|S_{10}|\geq|S_{01}|$. By
\eqref{eq:spectral-mismatch-rarity} and $\Delta^2\geq4A$, at most
$|S_{10}|/4$ vertices of $S_{10}$ are exceptional. Select a nonzero
line at each ordinary vertex and retain a direction selected at
least half the time, say columns. There are
$m\geq3|S_{10}|/8$ distinct selected columns, with other endpoints
in a set $T\subseteq S_{00}$ satisfying
\[
 |T|\geq\frac{m}{\Delta}\geq\frac{3}{16\Delta}|S_0|,
 \qquad
 |T|\leq\frac{B}{\Delta}|S_{10}|.
\]
Thus
\[
 \frac{m}{|T|}\geq\frac{3\Delta}{8B}
                     =\frac32\alpha\Delta.
\]
If $\theta$ is the exceptional proportion of $T$, the same mean is
at most $\alpha\Delta+\theta\Delta$. Hence
$\theta\geq\alpha/2$, and
\[
 |S_{00}^{\mathrm e}|\geq\frac{3\alpha}{32\Delta}|S_0|.
\]
This contradicts~\eqref{eq:spectral-mismatch-rarity}, which bounds
the same quantity by $A|S_0|/\Delta^2$, since
$\Delta>32A/(3\alpha)$. The row case is the reflected argument.
\end{proof}

\subsection{Sequential decoding and confinement}

We use the sequential mismatch decoder
of~\cite[Sections~4--5]{LeverrierZemorDecode}, with a half-weight
improvement threshold. Its inputs are the exact local syndrome
blocks and the incidence and coordinate tables; its moves are found
by searches in the fixed local sum-codes.

For an $X$-error, at every $v\in V_{01}\sqcup V_{10}$ choose a
minimum-Hamming-weight representative $\epsilon_v$ of its local
syndrome, using a fixed-size search. Extend local vectors by zero
and put
\[
 e'_{01}=\sum_{v\in V_{01}}\epsilon_v,\qquad
 e'_{10}=\sum_{v\in V_{10}}\epsilon_v,\qquad
 \zeta_0=e'_{01}+e'_{10}.
\]
Initialise $\zeta=\zeta_0$ and
$\widehat C_0=\widehat C_1=\widehat R_0=\widehat R_1=0$.
While $\zeta\ne0$, find $v\in V_{ij}$ and $u\in\Sigma_v$
satisfying~\eqref{eq:spectral-mismatch-progress}, choose a
minimum-line decomposition $u=c+r$, and update
\[
 \zeta\leftarrow\zeta+u,\qquad
 \widehat C_j\leftarrow\widehat C_j+c,\qquad
 \widehat R_i\leftarrow\widehat R_i+r.
\]
If no such vector exists, declare failure. At $\zeta=0$, return
\begin{equation}
 \widehat e=e'_{01}+\widehat C_1+\widehat R_0.
 \label{eq:spectral-decoder-output}
\end{equation}

\begin{proof}[Completion of the proof of Theorem~\ref{thm:spectral-transfer}]
The distance assertion was proved above. For decoding, replace the
unknown error $e$ in the analysis by a minimum-weight representative
of $e+S_X$, of weight $t=\operatorname{wt}_{S_X}(e)$ and with the
same syndrome. At each odd vertex,
\[
 e|_{Q(v)}+\epsilon_v\in\Sigma_v,\qquad
 \operatorname{wt}(\epsilon_v)\leq\operatorname{wt}(e|_{Q(v)}).
\]
Product-expansion gives a decomposition of this sum using at most
$2\operatorname{wt}(e|_{Q(v)})/(\kappa\Delta)$ lines. Summing over
the two odd types produces four initial fields representing
$\zeta_0$, with total line count at most $4t/(\kappa\Delta)$.
Also $\operatorname{wt}(\zeta_0)\leq2t$.

For any prefix of flips, the mismatch-weight decrease gives
\[
 \sum_u\operatorname{wt}(u)
      \leq2\operatorname{wt}(\zeta_0)\leq4t.
\]
Each minimum-line flip decomposition uses at most
$\operatorname{wt}(u)/(\kappa\Delta)$ lines. Adding these
decompositions to the initial representation shows that throughout
the procedure
\begin{equation}
 \mu(\zeta)\leq\frac{4t}{\kappa\Delta}
       +\frac{1}{\kappa\Delta}\sum_u\operatorname{wt}(u)
       \leq\frac{8t}{\kappa\Delta}<aM
       \qquad(t<\gamma n).
 \label{eq:spectral-decoder-line-control}
\end{equation}
The last inequality follows from
$\gamma=\kappa a/(8\Delta)=\delta^2\kappa^2/(2^{18}\Delta)$.
Lemma~\ref{lem:spectral-mismatch-reduction} prevents failure. Every
move decreases the integer mismatch weight, so the procedure
terminates after at most $\operatorname{wt}(\zeta_0)$ moves.

At termination,
\[
 \zeta_0=\widehat C_0+\widehat C_1+\widehat R_0+\widehat R_1,
\]
and the output also equals
$e'_{10}+\widehat C_0+\widehat R_1$. At each odd vertex it therefore
differs from $\epsilon_v$ by a local vector in $\Sigma_v$, and has
the prescribed syndrome. To prove logical correctness, add the
accumulated fields to the initial decompositions of
$e|_{Q(v)}+\epsilon_v$. Their two odd-type partial sums both equal
$e+\widehat e$, and their total line count satisfies the strict
bound in~\eqref{eq:spectral-decoder-line-control}. Since
$a<a_d$, Lemma~\ref{lem:spectral-line-exactness} gives
$e+\widehat e\in S_X$.

Only local searches are performed. For fixed local data, precompute
minimum syndrome representatives, minimum-line decompositions, and
the possible reducing moves. Initialise local mismatch views and a
queue of vertices admitting a move in $O(n)$ indexed word
operations. A flip changes at most $\Delta^2$ qubits and affects
at most $4\Delta^2$ local stars; only these local tests need
refreshing. There are $O(n)$ moves, giving the asserted running
time. Duality proves the corresponding guarantee for $Z$-errors.
A Pauli error of weight less than $\gamma n$ has both components
in range.

For confinement, let $B_0$ count the nonzero local syndrome blocks
and put $W_0=\sum_v\operatorname{wt}(\epsilon_v)$. A zero syndrome
block has zero minimum representative, while every representative
has weight at most $\Delta^2$. Hence
\[
 W_0\leq\Delta^2B_0
       \leq\Delta^2\operatorname{wt}(H_Ze^T),\qquad
 \operatorname{wt}(\zeta_0)\leq W_0.
\]
Decoder success gives $\sum_u\operatorname{wt}(u)\leq2W_0$.
For a minimum-line flip decomposition, product-expansion gives
\[
 \operatorname{wt}(c)+\operatorname{wt}(r)
 \leq\Delta\bigl(\ell(c)+\ell(r)\bigr)
 \leq\frac{\operatorname{wt}(u)}{\kappa}.
\]
The output~\eqref{eq:spectral-decoder-output} therefore has weight
at most
\[
 W_0+\frac1\kappa\sum_u\operatorname{wt}(u)
       \leq(1+2/\kappa)W_0.
\]
Since $\widehat e$ lies in the original error coset,
$\operatorname{wt}_{S_X}(e)\leq\operatorname{wt}(\widehat e)$.
This proves~\eqref{eq:spectral-confinement-bound}; the dual argument
is identical.
\end{proof}

The confinement estimate uses the prescribed matrices formed by
concatenating a basis of every local check space, retaining any
dependencies between different vertices. With these matrices,
\eqref{eq:spectral-confinement-bound} holds throughout the stated
range of reduced weights.

\subsection{Direct quaternionic spectral input}
\label{subsec:direct-quaternionic-input}

Quaternionic congruence quotients supply finite groups with
directional Ramanujan estimates in every positive characteristic.
We establish the arithmetic input and then use the directional
generators to form strictly framed left--right square complexes.

Fix a prime $p$, a power $q=p^e$, and distinct elements
$S_0=\{\tau_1,\ldots,\tau_d\}\subseteq\mathbb F_q^\times$, where $d\geq2$.
Put $\Delta=q+1$, $K=\mathbb F_q(t)$, and
\[
 L=\mathbb F_{q^2}(t),\qquad
 D=(L/K,\overline{\phantom{x}},t)
   =L\{F\}/(F^2=t,\ F\alpha=\bar\alpha F).
\]
For $\tau\in S_0$ let
\[
 \mathcal A_\tau=
 \{[1+\alpha F]:\alpha\in\mathbb F_{q^2},\
                         N_{\mathbb F_{q^2}/\mathbb F_q}(\alpha)=\tau^{-1}\},
 \qquad
 \Gamma_S=\langle\mathcal A_\tau:\tau\in S_0\rangle.
\]
The brackets denote projective classes.  The sets $\mathcal A_\tau$
are inverse closed and have cardinality $\Delta$.  The interchange
formula~(8.2) holds in every characteristic.

\begin{theorem}[Direct quaternionic congruence spectra]
\label{thm:direct-quaternionic-spectra}
Set
\[
 B_0(t)=t\prod_{\tau\in S_0}(t-\tau).
\]
There is $m_0$ such that every even $m\geq m_0$ admits a monic
irreducible polynomial $P$ of degree $m$ with $P\equiv1\pmod{B_0}$.
For every such $P$, let $\Gamma_S(P)$ be the kernel of projective
reduction and put $G_P=\Gamma_S/\Gamma_S(P)$.  Then
\[
 G_P\cong\operatorname{PSL}_2(\mathbb F_{q^m}),\qquad
 N_P:=|G_P|=\frac{q^m(q^{2m}-1)}{\gcd(2,q^m-1)}.
\]
Each $\mathcal A_{\tau_i}$ maps injectively to a generating set of $G_P$.
The quotient
\[
 X_P=\Gamma_S(P)\backslash T_\Delta^d
\]
is a directional product cube complex with $N_P$ vertices.  Its
directional adjacency matrices $M_i$ are commuting real symmetric
matrices, and every directional graph is simple, connected, nonbipartite,
and Ramanujan:
\[
 M_i\mathbf1=\Delta\mathbf1,\qquad
 \left\|M_i\bigm|_{\mathbf1^\perp}\right\|\leq2\sqrt q.
\]
For every nonempty $J\subseteq[d]$, the biadjacency matrix between
fixed types $\epsilon$ and $\epsilon+\sum_{i\in J}e_i$ in the full
type lift, with one edge for each $J$-cube, is
\[
 P_J=\prod_{i\in J}M_i,\qquad
 P_J\mathbf1=\Delta^{|J|}\mathbf1,\qquad
 \left\|P_J\bigm|_{\mathbf1^\perp}\right\|
       \leq(2\sqrt q)^{|J|}.
\]
These assertions include $p=2$.  For fixed $p$ and $d$, the power
$q=p^e$ can be taken arbitrarily large before the level $P$ varies.
\end{theorem}

\begin{proof}
The quaternion algebra is ramified precisely at $0$ and $\infty$.
The generators and the simply transitive vertex action on
$T_\Delta^d$, including characteristic two, are described in
\cite[Section~2.7]{RungtanapiromStixVdovina}.

\paragraph{Prime levels and the finite image.}
For the fixed modulus $B_0$, the prime-polynomial estimate gives
\[
 \#\{P\text{ monic irreducible}:\deg P=m,\ P\equiv1\pmod{B_0}\}
 =\frac{q^m}{m\varphi(B_0)}
       +O_{q,B_0}\!\left(\frac{q^{m/2}}m\right);
\]
see \cite[Section~2.2, equation~(3)]{BankBarySorokerRosenzweig}.
Thus the required primes exist in every sufficiently large even degree.
Write $E=\mathbb F_q[t]/(P)$ and $\theta=t\bmod P$.
Choose a constant-field generator $Z$, with $Z^2=c_0$ in odd
characteristic and $Z^2+Z=c_0$ in characteristic two.  The defining
quadratic is irreducible over $\mathbb F_q$ and has a root $z$ in $E$,
since $m$ is even.  The order
$\mathbb F_q[t,B_0^{-1}]\langle Z,F\rangle$ reduces to $M_2(E)$ under
\[
 Z\longmapsto
 \begin{cases}
  \operatorname{diag}(z,-z),&p\ne2,\\
  \operatorname{diag}(z,z+1),&p=2,
 \end{cases}
 \qquad
 F\longmapsto\begin{pmatrix}0&\theta\\1&0\end{pmatrix}.
\]
The four basis elements $1,Z,F,ZF$ remain independent.
The determinant of $1+\alpha F$, for $N(\alpha)=\tau^{-1}$, is
$1-\theta/\tau\ne0$.

For the single-direction subgroup
$\Gamma_\tau=\langle\mathcal A_\tau\rangle$, strong approximation,
with its fixed congruence condition at $0$, gives
\[
 \operatorname{PSL}_2(E)\leq\operatorname{im}(\Gamma_\tau)
                         \leq\operatorname{PGL}_2(E);
\]
see \cite[Section~6.5]{RungtanapiromStixVdovina}.
In odd characteristic,
\[
 N_{E/\mathbb F_q}(1-\theta/\tau)
       =\tau^{-m}P(\tau)=\tau^{-m}
\]
is a square.  An element of $E^\times$ is a square precisely when
its norm to $\mathbb F_q$ is a square, so the directional image lies
in $\operatorname{PSL}_2(E)$.  In characteristic two
$\operatorname{PGL}_2(E)=\operatorname{PSL}_2(E)$.
Consequently each directional image, and the full image $G_P$, is
$\operatorname{PSL}_2(E)$.

\paragraph{Local incidence and cell stabilizers.}
Increase $m_0$ so that $m>2d$.  A word of length at most $2d$ is
represented by a product of factors $1\pm\alpha F$ whose coordinates
in $1,Z,F,ZF$ have degree at most $d$ in $t$.  Two projectively
distinct such products have a nonzero coordinate minor of degree at
most $2d$.  Their reductions therefore remain distinct.  This preserves
the directional generators and all mixed factorisation tables.

The action of $\Gamma_S(P)$ is free on vertices.  If a nonidentity
element stabilized a cube, it would send a corner to a different
corner.  Vertex transitivity conjugates it to a mixed word of length
at most $d$, while normality keeps that word in $\Gamma_S(P)$.
Short-word injectivity excludes this possibility.  Thus the prime
kernel acts freely on cells, also in characteristic two, and $X_P$
has the asserted local product structure.

\paragraph{Directional Ramanujan bounds.}
The graph in direction $\tau$ is also the tree quotient associated
with $\Gamma_\tau(P)$.  Its reduction image is $G_P$, so it is connected.
Short-word injectivity makes it simple.  For $|E|>3$, the group
$\operatorname{PSL}_2(E)$ is perfect.  Indeed, commutators of
$\operatorname{diag}(a,a^{-1})$, with $a^2\ne1$, and upper unipotents
give all upper unipotents; conjugation gives the lower ones, and
these generate $\operatorname{SL}_2(E)$.  A connected bipartite Cayley
graph would give a nontrivial homomorphism $G_P\to\mathbb Z/2\mathbb Z$.
Hence each directional graph is nonbipartite.

For completeness, the automorphic argument works also in
characteristic two.  Fix $v=t-\tau$, put
$H_v=\operatorname{PGL}_2(K_v)$ and
$K_v^0=\operatorname{PGL}_2(\mathcal O_v)$, and let
$\overline H=\operatorname{PGL}_1(D)$.
At $0$, let $\mathfrak m_0$ be the radical of the local maximal order
and let $U_0$ be the kernel of conjugation on
$\mathfrak m_0/\mathfrak m_0^2$; equivalently, $U_0$ is the image
of $1+\mathfrak m_0$ in $\overline H(K_0)$.
For split places $w$, take the maximal compacts $K_w^0$ determined
by the maximal order of
\cite[Section~2.2]{RungtanapiromStixVdovina}.  Put
\[
 U_P=\ker\bigl(K_P^0\to\operatorname{PGL}_2(E)\bigr),\qquad
 U^v=U_0\times\overline H(K_\infty)\times U_P
          \times\prod_{w\notin\{0,\infty,v,P\}}K_w^0.
\]
The group $\overline H(K_\infty)$ is compact, and the congruence
description in \cite[Sections~2.6--2.7 and~6.5]{RungtanapiromStixVdovina}
gives
$\overline H(K)\cap(H_vU^v)=\Gamma_\tau(P)$.
Thus $\Gamma_\tau(P)\backslash H_v$ is the summand indexed by the
identity double coset in
\[
 \overline H(K)\backslash\overline H(\mathbb A_K)/U^v
     =\coprod_\alpha\Lambda_\alpha\backslash H_v.
\]
There are finitely many summands: the adelic quotient is compact
because $D$ is division, and its quotient by $H_vU^v$ is discrete.
Extension by zero intertwines the $H_v$-action.  The
$K_v^0$-invariant functions on the required summand are graph vertex
functions, with Haar measure proportional to counting measure.

Global Jacquet--Langlands in positive characteristic identifies each
automorphic constituent with a reduced-norm character or a cuspidal
$\operatorname{GL}_2$ transfer, with the same local representation at
$v$; see \cite[Theorem~3.2]{BadulescuRoche} and
\cite[Section~6.6.4]{RungtanapiromStixVdovina}.
In degree two the noncuspidal discrete transfers are the character case.
A spherical character of $\operatorname{PGL}_2(K_v)$ is trivial or
$g\mapsto(-1)^{v(\det g)}$, since it factors through
\[
 K_v^\times/
    \bigl(\mathcal O_v^\times(K_v^\times)^2\bigr)
       \cong\mathbb Z/2\mathbb Z.
\]
This description remains valid in characteristic two.
The corresponding adjacency eigenvalues are $\pm(q+1)$.
For a cuspidal constituent, Drinfeld's theorem~\cite{Drinfeld} gives
the eigenvalue $\sqrt q(\alpha+\alpha^{-1})$, with $|\alpha|=1$.
Connectivity and nonbipartiteness leave only the constant eigenvector
among the trivial eigenvalues.  This proves the bound $2\sqrt q$.

\paragraph{Mixed directions.}
The inverse-closed generating sets give real symmetric matrices.
Unique square completion gives $M_iM_j=M_jM_i$.
The fixed-type diagonal is the product $P_J$ by the mixed-path
count in Section~10.  Since every $M_i$ preserves $\mathbf1^\perp$,
\[
 \left\|P_J\bigm|_{\mathbf1^\perp}\right\|
 \leq\prod_{i\in J}
       \left\|M_i\bigm|_{\mathbf1^\perp}\right\|
 \leq(2\sqrt q)^{|J|}.
\]
Finally, powers $q=p^e$ are unbounded, so all prescribed lower bounds
on $q$, including $q-1\geq d$, can be met before fixing the local data.
\end{proof}

\begin{remark}[Type signs]
The estimates in Theorem~\ref{thm:direct-quaternionic-spectra} are
between fixed type classes.  On the whole full type lift, the
direction-$i$ operator is $M_i\otimes F_i$, where $F_i$ flips the
$i$th type coordinate.  Type characters, extended constantly over
$G_P$, give eigenvalues $\pm\Delta$.  Similarly the
$J$-diagonal has type-sign eigenvalues $\pm\Delta^{|J|}$.
The spectrum therefore consists of these type-sign modes and
the eigenvalues controlled on $\mathbf1^\perp$ in the base group
coordinate. In particular, the four-type square lift has two
opposite-type bipartite diagonal graphs; each has degree $\Delta^2$,
trivial eigenvalues $\pm\Delta^2$, and all remaining eigenvalues
of absolute value at most $4q$.
\end{remark}

\subsection{Strictly framed left--right square complexes}
\label{reglue:subsection}

Let $G$ be a finite group and $A,B$ inverse-closed generator
families. Put $\Delta_A=|A|$ and $\Delta_B=|B|$. The left and
right actions define the following four-type square complex.
Generator occurrences are retained as labels, even if their images
in $G$ coincide; in formulas we also write $a,b$ for these images.

Take four vertex classes $G_{00},G_{01},G_{10},G_{11}$ and one
square $q(g,a,b)$ for every $(g,a,b)\in G\times A\times B$, with
corners
\begin{equation}
 g_{00},\qquad (ag)_{01},\qquad (gb)_{10},\qquad (agb)_{11}.
 \label{reglue:corners}
\end{equation}
The $A$-sides are
\[
 g_{00}\longleftrightarrow(ag)_{01},\qquad
 h_{10}\longleftrightarrow(ah)_{11},
\]
and the $B$-sides are
\[
 g_{00}\longleftrightarrow(gb)_{10},\qquad
 h_{01}\longleftrightarrow(hb)_{11}.
\]
Each displayed side is indexed by its initial group element and
its generator label. The boundary of $q(g,a,b)$ uses the bottom
and top $A$-sides indexed by $(g,a)$ and $(gb,a)$, and the left
and right $B$-sides indexed by $(g,b)$ and $(ag,b)$.
Squares remain distinct when their vertex images happen to agree.
Denote the resulting square complex by $\mathcal X^{\rm lr}(G;A,B)$.

\begin{proposition}[Cartesian charts and strict framing]
\label{reglue:framing}
Every vertex has a Cartesian square neighbourhood $A\times B$.
The generator labels define a strict Cartesian framing, and
\[
 |G_{ij}|=|G|,\qquad |Q|=|G|\Delta_A\Delta_B.
\]
Consequently every fixed pair of component codes defines a
compatible datum on this complex.
\end{proposition}

\begin{proof}
The inverse local charts at a vertex with group coordinate $h$ are
\begin{equation}
\begin{array}{c|c}
 \text{vertex}&(a,b)\longmapsto\text{incident square}\\ \hline
 h_{00}&q(h,a,b)\\
 h_{01}&q(a^{-1}h,a,b)\\
 h_{10}&q(hb^{-1},a,b)\\
 h_{11}&q(a^{-1}hb^{-1},a,b).
\end{array}
\label{reglue:charts}
\end{equation}
Each is a bijection because its corner equation uniquely determines
the first entry of $q$. The chart label of an incoming $A$-side is
$a$, although reversing its Cayley orientation would use $a^{-1}$;
the analogous convention applies to $b$. Thus the labels in
\eqref{reglue:charts} refer to the typed sides themselves.

Along an $A$-side, the common squares have fixed label $a$ and
varying label $b$ at both endpoints. Along a $B$-side they have
fixed $b$ and varying $a$. All transverse label transitions are
therefore the identity. This proves strictness and compatibility.
The count follows from the indexing of $Q$. The four types make
the corners of every square distinct, also when generator labels
represent involutions.
\end{proof}

\begin{proposition}[A product-quotient description]
\label{reglue:product-quotient}
The complex $\mathcal X^{\rm lr}(G;A,B)$ is the quotient of a
Cartesian product of two bipartite Cayley graphs by a free diagonal
$G$-action. The product is a cubical cover of degree $|G|$.
\end{proposition}

\begin{proof}
Let $Y_A$ have vertices $(x,i)\in G\times\{0,1\}$ and edges
$(x,0)\longleftrightarrow(ax,1)$ labelled $a$. Let $Y_B$ have
vertices $(y,j)$ and edges
$(y,0)\longleftrightarrow(b^{-1}y,1)$ labelled $b$.
These are bipartite doubles of left Cayley graphs; inversion
closure permits the second indexing convention. Right diagonal
multiplication
\[
 ((x,i),(y,j))\cdot h=((xh,i),(yh,j))
\]
preserves the labelled graphs and their product. Its vertex orbits
are identified by
\[
 ((x,i),(y,j))\longmapsto (xy^{-1})_{ji}.
\]
The four corners of a product of the displayed edges consequently
map to \eqref{reglue:corners}, with $g=xy^{-1}$, and its sides
have the prescribed indices. This identifies the cubical quotient.
The action is free on vertices and preserves types; a stabilizer
of a cell fixes its unique corner of any given type and is trivial.
The quotient map is therefore a cubical cover of the stated degree.
\end{proof}

\paragraph{Directional spectra.}
Write
\[
 L_Af(g)=\sum_{a\in A}f(ag),\qquad
 R_Bf(g)=\sum_{b\in B}f(gb).
\]
The adjacent-type biadjacency matrices are $L_A$ and $R_B$.
Inversion identifies each left Cayley graph with the corresponding
right Cayley graph. If their mean-zero norms are at most
$\lambda_A,\lambda_B$, the same bounds hold here. Left and right
actions commute, and the two opposite-type biadjacency matrices are
\[
 P_0=L_AR_B,\qquad P_1=L_A^{\mathsf T}R_B=L_AR_B.
\]
Both preserve $\mathbf1^\perp$, so their norms there are at most
$\lambda_A\lambda_B$. The equality for $P_1$ uses inversion
closure of $A$, with multiplicities retained.

Apply this construction with $G=G_P$, $A=A_P$, and $B=B_P$.
Theorem~\ref{thm:direct-quaternionic-spectra} gives
$\Delta_A=\Delta_B=q+1$ and
$\lambda_A,\lambda_B\leq2\sqrt q$. The square complex has
type classes of size $|G_P|$ and
$n_P=|G_P|(q+1)^2$ squares, directional mean-zero norm at most
$2\sqrt q$, and opposite-type norm at most $4q$. Strict framing
allows the two-sided robust component pairs to be chosen
independently of the arithmetic level. Their tensor checks
commute by Theorem~\ref{thm:square-css}, and the spectral transfer
theorem applies once its local degree conditions are met.

The advantage of this realization is that the quaternionic
generators supply the spectral bounds while the strict Cartesian
framing permits a freely chosen fixed robust component pair.
The square coordinates are explicit group products, and the same
local codes and decoder tables apply at every congruence level.
This realizes the four-type left--right quantum Tanner incidence
of Leverrier--Z\'emor~\cite{LeverrierZemorQTC,LeverrierZemorDecode}
using the specified quaternionic quotient and generators.

\subsection{Robust component codes and prescribed rates}
\label{subsec:reglue-local-codes}

All transverse transports are the identity, so every fixed component
pair is holonomy invariant. We now make the choice of a robust pair
effective and fix the local data before the congruence level varies.

\begin{lemma}[Effective selection of the local datum]
\label{reglue:local-selection}
Fix a prime $p$ and a rational $0<\rho<1/2$. There exist a fixed
power $q=p^e$, $\Delta=q+1$, positive rational $\delta,\kappa$,
and binary component codes with
\[
 k:=\dim C_A=\lfloor\rho\Delta\rfloor,\qquad
 \dim C_B=\Delta-k,
\]
such that both component pairs are $\kappa$-product expanding,
all four component codes have distance at least $\delta\Delta$,
and \eqref{eq:spectral-degree-conditions} holds. Such a choice can
be found by a terminating deterministic finite search over
independently chosen component codes of the stated complementary
dimensions.
\end{lemma}

\begin{proof}
Put $\varepsilon=\rho/2$. Let $H_2$ denote binary entropy and
$H_2^{-1}$ its inverse with values in $[0,1/2]$. The proof of
\cite[Theorem~1, equation~(7)]{KalachevPanteleevRobust} permits
the fixed positive constant
\[
 \kappa_0=\frac12\min\left\{
       \frac14\bigl[H_2^{-1}(\varepsilon/8)\bigr]^2,
       H_2^{-1}(\varepsilon^2/8)\right\}.
\]
Choose rational $0<\kappa<\kappa_0$ and set $\delta=\kappa$.
For $\Delta\geq2/\rho$, both dimensions and both codimensions
are at least $\varepsilon\Delta$. The theorem, applied to
independent random codes of the displayed dimensions, gives
product expansion with probability tending to one. Their duals
are again independent uniform codes of complementary dimensions.
A union bound gives the property for both pairs simultaneously
at every sufficiently large length; this is the argument in the
proof of \cite[Corollary~1]{KalachevPanteleevRobust}.
Putting any nonzero component word on one matrix line in the
appropriate sum-code shows that product expansion implies
distance at least $\kappa\Delta$ for all four codes.

The constants $\delta,\kappa$ were fixed before choosing the
degree. Powers $p^e$ are unbounded, so some $\Delta=p^e+1$
lies beyond the existence threshold and satisfies both degree
inequalities. We also require $q-1\geq2$ for the two arithmetic
directions.

For effectiveness, enumerate these powers in increasing order.
At each degree satisfying the numerical gates, enumerate pairs
of row-reduced binary generator matrices with dimensions
$k,\Delta-k$. Compute the four codeword spaces and their
distances. For each of the two sum-codes, enumerate all
column--row decompositions and record the minimum line count
for each resulting vector. The product-expansion inequalities
with rational $\kappa$ are then exact finite tests. Every
degree requires a finite computation, and the existence result
guarantees eventual success. Fix the first successful pair,
its bases, dual bases, and local decoder tables.
\end{proof}

This finite preprocessing is performed once, after the
characteristic and target component rate are fixed and before
the congruence level varies. The chosen component codes are
installed through the four charts~\eqref{reglue:charts}; their
compatibility then holds at every level.

\begin{corollary}[Quaternionic quantum Tanner families]
\label{cor:direct-arithmetic-prescribed-rate}
Fix a prime $p$ and $0<R<1$. There exist a power $q=p^e$,
fixed binary component codes, constants $\eta,\gamma,\chi>0$,
a fixed polynomial $B_0$, and $m_0$ such that every admissible
prime $P$ of even degree $m\geq m_0$ gives a binary square code
on $\mathcal X^{\rm lr}(G_P;A_P,B_P)$ with
\[
 n_P=(q+1)^2\frac{q^m(q^{2m}-1)}{\gcd(2,q^m-1)},\qquad
 K_P\geq Rn_P,\qquad d_P\geq\eta n_P.
\]
Every row and column of either prescribed check matrix has
weight at most $\Delta^2$, where $\Delta=q+1$. The sequential
decoder corrects each Pauli component of reduced weight less
than $\gamma n_P$ in $O(n_P)$ indexed word operations, from
exact syndromes, and the small-set syndrome bound holds with
constant $\chi$. One may take
\[
 \eta=\frac{\delta^2\kappa^2}{1024\Delta},\qquad
 \gamma=\frac{\delta^2\kappa^2}{2^{18}\Delta},\qquad
 \chi=\frac{\kappa}{\Delta^2(\kappa+2)}.
\]
All local data are fixed before the level varies.
\end{corollary}

\begin{proof}
Choose rational $0<\rho<1/2$ with $(1-2\rho)^2>R$, and
apply Lemma~\ref{reglue:local-selection}. Choose two distinct
nonzero arithmetic directions and the modulus $B_0$ of
Theorem~\ref{thm:direct-quaternionic-spectra}. At every admissible
level, Proposition~\ref{reglue:framing} gives the compatible
component datum. The checks are
\[
 \begin{aligned}
 S_X&=\sum_{v\in V_{00}\sqcup V_{11}}
       \iota_v(C_A\otimes C_B),\\
 S_Z&=\sum_{v\in V_{01}\sqcup V_{10}}
       \iota_v(C_A^\perp\otimes C_B^\perp).
 \end{aligned}
\]
Along a common side, the two restrictions are scalar multiples
of words in a component code and its dual, in the same coordinates.
Their dot product vanishes, proving $S_X\perp S_Z$.

There are $2|G_P|k(\Delta-k)$ prescribed checks of either
Pauli type. Hence
\[
 K_P\geq|G_P|\bigl(\Delta^2-4k(\Delta-k)\bigr)
       =|G_P|(\Delta-2k)^2,
\]
and
\[
 \frac{K_P}{n_P}\geq(1-2k/\Delta)^2
                   \geq(1-2\rho)^2>R.
\]
A check is supported on one star of size $\Delta^2$. Each
qubit belongs to two stars of each Pauli type and therefore
to at most $2k(\Delta-k)\leq\Delta^2/2$ checks in either
matrix. This proves the claimed sparsity.

The directional bounds are
$2\sqrt q\leq2\sqrt\Delta$, and the opposite-type bound
is $4q\leq4\Delta$. Thus all hypotheses of
Theorem~\ref{thm:spectral-transfer}, including its degree
conditions, are verified. That theorem supplies the displayed
distance, decoding, and syndrome constants. Finally, the group
order in Theorem~\ref{thm:direct-quaternionic-spectra} gives
the block length, which tends to infinity with $m$.
\end{proof}

The two inputs to the family are the product-expansion theorem
for random component codes and the quaternionic directional
Ramanujan theorem. Their combination gives every prescribed rate
$R\in(0,1)$ in every positive arithmetic characteristic, together
with fixed local data, positive relative distance, and the stated
linear-time decoding guarantee.

\section{Output-linear construction of the check matrices}

We describe the cost of assembling the sparse check matrices from
indexed incidence tables and given component codes. Section~14
constructs these tables from the arithmetic congruence data.

We count operations on indexed adjacency and incidence tables. For
fixed local parameters, an index fits in a word of $O(\log n)$ bits,
and one table lookup, index operation, or binary-field operation counts
as one word operation. Under this convention the procedures below take
$O(n)$ operations. The explicit binary output has $O(n\log n)$ bits, since each nonzero
entry carries row and column indices. Charging a polynomial in the index
length for indexed access and arithmetic gives an
$O(n\operatorname{polylog}n)$ bit bound. Section~14 includes the cost of
constructing the finite arithmetic complex itself.

\subsection{The two-colour square code}

Suppose the two-coloured digraph is given by indexed adjacency lists
for $E_A,E_B$, a factorisation table, and bases for the component codes.
An oracle may replace the table, provided its evaluation cost is added
to the bounds below. Put $N=|V|$ and $n=N\Delta_A\Delta_B$.

\begin{enumerate}
\item For every composable $A$-then-$B$ path $ab$, look up
$\varphi(ab)=b'a'$. Create its square qubit and record its four lifted
corners and four lifted sides. Each square has exactly one such path,
so this creates precisely $n$ qubits.
\item Group the square records at each lifted vertex according to the
Cartesian chart~\eqref{eq:local-cartesian}. The same records give the transition
permutations~\eqref{eq:transition-maps}.
\item At every $x\in V_0$, take tensor products of the chosen bases of
$\mathcal A_x$ and $\mathcal B_x$, place them on $Q(x)$, and extend them by zero.
These are the displayed rows of $H_X$.
\item Compute bases of $\mathcal A_y^\perp$ and $\mathcal B_y^\perp$ by Gaussian
elimination in the component spaces. At every $y\in V_1$, extend their
tensor products by zero to obtain the displayed rows of $H_Z$.
\end{enumerate}

\begin{proposition}[Square-code complexity]
With constant-time access to the factorisation table, the square
procedure uses
\[
 O\bigl(N(\Delta_A\Delta_B)^2
       +N\operatorname{poly}(\Delta_A+\Delta_B)\bigr)
\]
word operations in a direct sparse implementation. For fixed colour
degrees and fixed component-code descriptions, it uses $O(n)$ word
operations and writes $O(n)$ sparse entries, or $O(n\log n)$ bits
when the indices are recorded in binary.
\end{proposition}
\begin{proof}
There are $n$ squares to enumerate. The number of displayed rows is at
most
\[
 2N\bigl(k_Ak_B+(\Delta_A-k_A)(\Delta_B-k_B)\bigr),
\]
and each row has at most $\Delta_A\Delta_B$ nonzero entries. The
linear algebra for the dual bases takes place only in component spaces
of dimensions at most $\Delta_A$ and $\Delta_B$. These observations
give the claimed bound. For fixed local parameters, every output index
uses $O(\log n)$ bits.
\end{proof}

Compatibility can also be checked locally: transport a component
generator matrix across each lifted side and compare its row space
with the component code at the other endpoint. For fixed degrees this
adds only $O(n)$ word operations.

\subsection{The top-dimensional cubical code}

Suppose the directional edge lists and square-completion tables of $X$
are given. The cube containing a prescribed tuple of edge germs is
recovered by adjacent factorisations. Cubic compatibility makes the
result independent of the sequence of swaps. Retain
$N=|X_0|$, $D=\prod_i\Delta_i$, and $n=ND$.

\begin{enumerate}
\item Fix the type $0^d$. For every base vertex $v$ and tuple
\[
 (a_1,\ldots,a_d)\in\prod_{i=1}^d \mathsf A_i(v),
\]
create the unique top cube at $v_{0^d}$ with these edge germs. Store
its $2^d$ typed corners, its edge incidences, and the two-faces needed
for the transition tables. Each top cube has a unique $0^d$-corner,
so each of the $n$ qubits is created once.
\item Group the cube records at their vertices to obtain the local
bijections $\kappa_x$ of~(7.1). Their two-faces give the transition
permutations $\tau_e^i$.
\item At every selected $X$-vertex, form a pure-tensor basis of
$\bigotimes_i C_{i,x}$ and extend it by zero to $\Omega_d(X)$.
At every selected $Z$-vertex, do the same for
$\bigotimes_i C_{i,z}^\perp$.
\end{enumerate}

The output is the complete prescribed list of local tensor-basis
checks. Its row count gives the dimension bound of Section~7.

\begin{proposition}[Cubical-code complexity]
Put
\[
 \kappa_X=\prod_i k_i,\qquad
 \kappa_Z=\prod_i(\Delta_i-k_i).
\]
With indexed square-completion tables, the cubical procedure for
the prescribed local check lists uses
\begin{equation}
 \begin{split}
 O\Bigl(n2^dd^2+ND(s_X\kappa_X+s_Z\kappa_Z)\qquad\qquad\qquad\\
 {}+2^dN\sum_i\operatorname{poly}(\Delta_i)\Bigr).
 \end{split}
 \tag{13.1}
\end{equation}
word operations. For fixed dimension, directional degrees, and
component codes, this is $O(n)$ word operations, with $O(n)$ sparse
entries and an $O(n\operatorname{polylog}n)$ bit implementation.
\end{proposition}
\begin{proof}
Each of the $n$ top cubes has $2^d$ corners, $O(2^dd)$ edge
incidences, and $O(2^dd^2)$ two-face incidences. At most
$N(s_X\kappa_X+s_Z\kappa_Z)$ tensor-basis rows are displayed, each
with support at most $D$. The remaining local linear algebra computes
dual component bases. Summing these costs proves~(13.1). The fixed-data
bit bound includes the cost of the binary indices and indexed access.
\end{proof}

For the function-field quaternionic complexes, the square interchange
is given by~(8.2). With $q$ and the local directions fixed, this finite
table can be computed once. The same is true of fixed local component
bases and their duals. Thus, once the finite quotient $G_I$ and its
directional Cayley lists have been enumerated, the check matrices are
assembled in the complexity just stated.

\section{Construction from congruence data}
\label{sec:congruence-complexity}

We bound the bit cost of producing the finite complexes and
prescribed check matrices used above. The arithmetic data for
the square family are the directional generating sets and their
left--right realization on the finite quotient. For the
top-dimensional examples, the local incidence is specified by
the quaternionic factorisation tables.

\subsection{Fixed data and the output representation}
The output consists of qubit and check labels and the nonzero
entries of both binary matrices, with binary row and column
indices. Dependent rows are retained. The constant field,
dimension, directional degrees, and fixed component-code bases
are chosen before the level varies. The square-family local
selection is the terminating procedure of
Lemma~\ref{reglue:local-selection}. Its tensor-basis supports,
syndrome minimizers, line decompositions, and reducing moves are
precomputed once. The quaternionic factorisation tables are
also precomputed for the top-dimensional construction.

For a monic irreducible $P\in\mathbb F_q[t]$, put
\[
 m=\deg P,\qquad F_P=\mathbb F_q[t]/(P).
\]
At the prime levels of Section~12, the quaternionic quotient is
$G_P=\operatorname{PSL}_2(F_P)$, so
\begin{equation}
 |G_P|=\frac{q^m(q^{2m}-1)}{\gcd(2,q^m-1)},\qquad
 \log|G_P|=\Theta(m).
 \label{eq:complexity-group-order}
\end{equation}

\begin{lemma}[Enumeration of the finite quotient]
\label{lem:complexity-group}
Given $P$, one can list $G_P$ without repetition in
$O(|G_P|\operatorname{poly}(m))$ bit operations, using
$O(m)$-bit labels. Multiplication, inversion, and conversion to
consecutive integer indices then cost $\operatorname{poly}(m)$
bit operations each.
\end{lemma}

\begin{proof}
Represent field elements by polynomials of degree below $m$.
Polynomial arithmetic and extended Euclid have polynomial bit
cost. Enumerate $\operatorname{SL}_2(F_P)$ by the disjoint
families
\[
 \begin{pmatrix}a&b\\c&(1+bc)/a\end{pmatrix}
 \quad(a\ne0,\ b,c\in F_P),\qquad
 \begin{pmatrix}0&b\\-b^{-1}&d\end{pmatrix}
 \quad(b\ne0,\ d\in F_P).
\]
These contain $q^m(q^{2m}-1)$ matrices. In odd characteristic
retain the smaller of $A,-A$ under a fixed ordering. In
characteristic two the centre is trivial. Multiplication and
inversion followed by this normalization have polynomial bit
cost. Sorting and binary search provide integer indices within
the same total bound.
\end{proof}

\subsection{Direct square enumeration}
Fix two quaternionic directions, with reduced generating sets
$A_P,B_P$, each of size $\Delta=q+1$. For the unconditional
family, enumerate $(g,a,b)\in G_P\times A_P\times B_P$ and
write the four corners
\[
 g_{00},\qquad (ag)_{01},\qquad
 (gb)_{10},\qquad (agb)_{11}.
\]
The local charts are~\eqref{reglue:charts}; their transverse
transitions are the identity. Thus group multiplication directly
indexes the qubits by $G_P\times A_P\times B_P$, with
$n_P=\Delta^2|G_P|$.

For a quaternionic chamber with $ab=b'a'$, the corresponding
typed corners are
\[
 g_{00},\qquad (ga)_{01},\qquad (gb')_{10},\qquad (gab)_{11}.
\]
The fixed interchange table and supplied compatible local
bases give the same direct incidence-and-check assembly.

\begin{proposition}[Construction of the square checks]
\label{prop:complexity-square}
For fixed local degrees, the square incidence tables and
coordinate transitions are constructed with $O(|G_P|)$ group
operations. On the left--right realization, fixed component
codes give sparse check matrices in
$O(n_P\operatorname{poly}(m))$ bit operations. The same bound
holds for quaternionic chambers with compatible local bases
supplied or generated within that bound.
\end{proposition}

\begin{proof}
Each index $(g,a,b)$ requires a bounded number of group
multiplications and fixed-table lookups. The corner and side
records give the local Cartesian charts. Section~13 then
writes the tensor-basis checks in bounded work per qubit for
fixed local parameters. Lemma~\ref{lem:complexity-group}
gives the bit cost. For quaternionic chambers, the fixed
interchange table computes the incidences and the supplied
compatible local bases give the tensor-basis checks.
\end{proof}

\subsection{The arithmetic construction bound}
Let $B_0$ be the fixed modulus of the arithmetic spectral
construction in Section~12, enlarged by any fixed excluded
factors. Require
\begin{equation}
 \deg P=m,\qquad m\text{ even},\qquad
 P\equiv1\pmod{B_0}.
 \label{eq:complexity-admissible-prime}
\end{equation}
The fixed-modulus prime-polynomial estimate supplies these
levels for every sufficiently large even $m$.

\begin{theorem}[Sparse construction at a growing congruence level]
\label{thm:complexity-arithmetic}
Fix the local data of the left--right square family in
Theorem~\ref{main:arithmetic}, or the top-dimensional
function-field family of Section~8. A deterministic algorithm
writes its prescribed sparse binary check matrices in
\[
 O(n_P\operatorname{polylog}n_P)
\]
bit operations, given either an admissible $P$ or a sufficiently
large even degree $m$. In either family $n_P=\Theta(q^{3m})$.
Finding $P$, splitting, and reducing the fixed quaternionic
data take at most
\[
 O(q^m\operatorname{poly}(m))
   =O(n_P^{1/3}\operatorname{polylog}n_P)
\]
bit operations. The same assembly bound holds for
quaternionic square chambers with compatible local data
supplied or generated within that bound.
\end{theorem}

\begin{proof}
Enumerate the $q^m$ monic degree-$m$ polynomials, testing the
congruence and irreducibility. Modular powering and polynomial
gcds give polynomial cost per test; existence guarantees
termination within $O(q^m\operatorname{poly}(m))$ bit operations.

Since $m$ is even, $\mathbb F_{q^2}$ embeds in $F_P$. Find a
root of a fixed defining polynomial by enumerating $F_P$.
In characteristic two an irreducible polynomial
$Z^2+Z+c_0$, $c_0\in\mathbb F_q$, gives the quadratic
constant extension, with conjugation sending a root $z$ to
$z+1$. In either characteristic use the splitting
\[
 \alpha\longmapsto
 \begin{pmatrix}\alpha&0\\0&\bar\alpha\end{pmatrix},
 \qquad
 F\longmapsto\begin{pmatrix}0&\xi\\1&0\end{pmatrix},
 \qquad \xi=t\bmod P.
\]
These satisfy $F^2=\xi$ and $F\alpha=\bar\alpha F$.
Evaluate the fixed generators and normalize their projective
matrices. At the selected levels their determinants are
squares. The fixed number of square-root searches and
reductions also costs $O(q^m\operatorname{poly}(m))$ bit
operations; in characteristic two the square roots are unique.

Enumerate $G_P$ by Lemma~\ref{lem:complexity-group} and form
the directional Cayley lists. For the square family use
Proposition~\ref{prop:complexity-square}. For the
top-dimensional family, the precomputed interchange table
(8.2) and Section~13.2 give the full type lift and its checks,
with $n_P=(q+1)^d|G_P|$. Both enumeration costs are
$O(|G_P|\operatorname{poly}(m))$. Equation~\eqref{eq:complexity-group-order}
gives $m=\Theta(\log n_P)$ and proves the bounds.
\end{proof}

\subsection{Finite covers with effective quotient data}
For a regular cover of a fixed finite complex with several
vertex orbits, choose lifts of the base faces and attaching
elements $\gamma_{bf}$ for facet incidences $f<b$. A finite
quotient $\theta:\Gamma_0\twoheadrightarrow G$ gives lifted
incidences
\[
 (g,b)\longmapsto(g\theta(\gamma_{bf}),f).
\]
Suppose that the attaching images are supplied, $G$ is enumerable in
$O(|G|\operatorname{polylog}|G|)$ bit operations, and its
operations and label conversions have polylogarithmic cost.
Copying the fixed base incidences and compatible local
matrices then gives the same bound. This includes the Hurwitz
construction of Section~8.2 with quotients and directional images
in such an effective representation.

For the prime-level square families, the characteristic, target
rate, local degrees, and component codes are fixed first.
Lemma~\ref{reglue:local-selection} gives their finite preprocessing.
The construction then outputs the complete prescribed sparse check
lists in $O(n_P\operatorname{polylog}n_P)$ bit operations as the
level grows. The same incidence tables and fixed local data support
the sequential decoder of Theorem~\ref{main:spectral}.

\section*{Acknowledgements}
Nadia S. Larsen was supported by the Research Council of Norway (RCN),
grants nos.~324944, 345433 and 361617. Part of this research was carried out during a visit of the second-named author to the Department of Mathematics at the University of Oslo in June 2026. She thanks her hosts for their hospitality.

\section*{Use of AI assistance}
An AI assistant (ChatGPT) was used for bibliographic research,
manuscript editing, assistance with developing a notion of strict Cartesian framing
and the decoding algorithms in section 12.


\begin{thebibliography}{99}

\bibitem{CalderbankShor}
A.~R. Calderbank and P.~W. Shor,
\emph{Good quantum error-correcting codes exist},
Phys. Rev. A \textbf{54} (1996), 1098--1105.

\bibitem{DinurHsiehLinVidick}
I. Dinur, M.-H. Hsieh, T.-C. Lin, and T. Vidick,
\emph{Good quantum LDPC codes with linear time decoders},
in: Proceedings of the 55th Annual ACM Symposium on Theory of Computing
(STOC 2023), ACM, 2023, 905--918.

\bibitem{DinurLinVidick}
I. Dinur, T.-C. Lin, and T. Vidick,
\emph{Expansion of higher-dimensional cubical complexes with application
to quantum locally testable codes}, arXiv:2402.07476v3, 2025.

\bibitem{KalachevPanteleevRobust}
G. Kalachev and P. Panteleev,
\emph{Two-sided robustly testable codes}, arXiv:2206.09973v3, 2023.

\bibitem{Gal} R. G. Gallager, \emph{Low-density parity-check codes}, I.R.E. Transactions on Information Theory, 1962-01, Vol.8(1), 21--28.

\bibitem{Gottesman}
D. Gottesman, \emph{Stabilizer codes and quantum error correction},
Ph.D. thesis, California Institute of Technology, 1997;
arXiv:quant-ph/9705052.

\bibitem{LarsenVdovina}
N.~S. Larsen and A. Vdovina,
\emph{Higher-dimensional digraphs from cube complexes and their spectral
theory}, Groups Geom. Dyn. \textbf{18} (2024), no.~4, 1427--1467.

\bibitem{LeverrierZemorQTC}
A. Leverrier and G. Z\'emor, \emph{Quantum Tanner codes},
in: 2022 IEEE 63rd Annual Symposium on Foundations of Computer Science
(FOCS), IEEE, 2022, 872--883.

\bibitem{LeverrierZemorDecode}
A. Leverrier and G. Z\'emor, \emph{Decoding quantum Tanner codes},
IEEE Trans. Inform. Theory \textbf{69} (2023), no.~8, 5100--5115.

\bibitem{MostadRosnesLin}
O.~\AA. Mostad, E. Rosnes, and H.-Y. Lin,
\emph{Asymptotically good generalized quantum Tanner codes},
IEEE J. Sel. Areas Inf. Theory \textbf{6} (2025), 367--382.
\href{https://doi.org/10.1109/JSAIT.2025.3594310}
{doi:10.1109/JSAIT.2025.3594310}.

\bibitem{PanteleevKalachev}
P. Panteleev and G. Kalachev,
\emph{Asymptotically good quantum and locally testable classical LDPC
codes}, in: Proceedings of the 54th Annual ACM SIGACT Symposium on Theory
of Computing (STOC 2022), ACM, 2022, 375--388.

\bibitem{RungtanapiromStixVdovina}
N. Rungtanapirom, J. Stix, and A. Vdovina,
\emph{Infinite series of quaternionic 1-vertex cube complexes, the
doubling construction, and explicit cubical Ramanujan complexes},
Internat. J. Algebra Comput. \textbf{29} (2019), no.~6, 951--1007.

\bibitem{VdovinaYangBaxter}
A. Vdovina,
\emph{Drinfeld--Manin solutions of the Yang--Baxter equation coming from
cube complexes}, Internat. J. Algebra Comput. \textbf{31} (2021), no.~4,
775--788.

\bibitem{Steane}
A.~M. Steane, \emph{Multiple-particle interference and quantum error
correction}, Proc. Roy. Soc. London Ser. A \textbf{452} (1996), 2551--2577.

\bibitem{Tanner}
R.~M. Tanner, \emph{A recursive approach to low complexity codes},
IEEE Trans. Inform. Theory \textbf{27} (1981), no.~5, 533--547.

\bibitem{MostadRosnesLinImproved}
O.~\AA. Mostad, E. Rosnes, and H.-Y. Lin,
\emph{Improved construction of generalized quantum Tanner codes},
International Symposium on Topics in Coding (ISTC), 2025, 1--5.
\href{https://doi.org/10.1109/ISTC65386.2025.11154489}
{doi:10.1109/ISTC65386.2025.11154489}.

\bibitem{BafnaLiNguyen}
M. Bafna, A. Li, and Q.~T. Nguyen,
\emph{Good quantum locally testable codes from product expansion},
\href{https://arxiv.org/abs/2609.26735}{arXiv:2609.26735}, 2026.

\bibitem{GayJeronimo}
W. Gay and F. Granha Jeronimo,
\emph{Asymptotically good quantum locally testable codes},
\href{https://arxiv.org/abs/2609.20780v2}{arXiv:2609.20780v2}, 2026.

\bibitem{SipserSpielman}
M. Sipser and D. A. Spielman,
\emph{Expander codes},
IEEE Trans. Inform. Theory \textbf{42} (1996), no.~6, 1710--1722.
\href{https://doi.org/10.1109/18.556667}{doi:10.1109/18.556667}.

\bibitem{ChenHuangLiuTang}
Y. Chen, M. M.-Y. Huang, Y. Liu, and E.-C. Tang,
\emph{Cubical sheaf complexes with constant expansion with applications
to asymptotically good qLTCs},
\href{https://arxiv.org/abs/2609.28028v1}{arXiv:2609.28028v1}, 2026.

\bibitem{BankBarySorokerRosenzweig}
E. Bank, L. Bary-Soroker, and L. Rosenzweig,
\emph{Prime polynomials in short intervals and in arithmetic progressions},
Duke Math. J. \textbf{164} (2015), no.~2, 277--295.
\href{https://arxiv.org/abs/1302.0625}{arXiv:1302.0625}.

\bibitem{BadulescuRoche}
A.~I. Badulescu and Ph. Roche,
\emph{Global Jacquet--Langlands correspondence for division algebras
in characteristic $p$},
Int. Math. Res. Not. IMRN \textbf{2017}, no.~7, 2172--2206.
\href{https://doi.org/10.1093/imrn/rnw094}{doi:10.1093/imrn/rnw094}.

\bibitem{Drinfeld}
V.~G. Drinfeld,
\emph{The proof of Peterson's conjecture for $GL(2)$ over a global
field of characteristic $p$},
Funct. Anal. Appl. \textbf{22} (1988), no.~1, 28--43.
\href{https://doi.org/10.1007/BF01077720}{doi:10.1007/BF01077720}.


\end{thebibliography}
\end{document}